\documentclass[trackchanges,twocolumn]{aastex701}
\usepackage{amsmath}
\usepackage{newunicodechar}
\newunicodechar{ʻ}{\textquotesingle}
\usepackage{printlen}

\begin{document}

\title{High-Resolution Spectroscopy of the Ultra-Hot Jupiter TOI-1518b with SPIRou/CFHT: \\ Detections of Refractory and Volatile Species in the Dayside Atmosphere}

\author[0000-0001-9796-2158]{Emily K.~Deibert}
\email{emily.deibert@uwaterloo.ca}
\affiliation{Department of Physics and Astronomy, University of Waterloo, 200 University Avenue West, Waterloo, Ontario N2L 3G1, Canada}
\affiliation{Waterloo Centre for Astrophysics, University of Waterloo, Waterloo, Ontario N2L 3G1, Canada}
\correspondingauthor{Emily K.~Deibert}
\email{emily.deibert@uwaterloo.ca}

\author[0000-0001-6391-9266]{Ernst de Mooij}%
\email{}
\affiliation{Astrophysics Research Centre, Queen’s University Belfast, Belfast BT7 1NN, UK}

\author[0000-0001-5349-6853]{Ray Jayawardhana}
\email{}
\affiliation{Department of Astronomy, California Institute of Technology, Pasadena, CA 91125, USA}

\author[0000-0003-4698-6285]{Stevanus K.~Nugroho}
\email{nugroho@eps.sci.isct.ac.jp}
\affiliation{Department of Earth and Planetary Sciences, School of Science, Institute of Science Tokyo, 2-12-1 Ookayama, Meguro, Tokyo 152-8551, Japan}
\affiliation{Astrobiology Center, NINS, 2-21-1 Osawa, Mitaka, Tokyo 181-8588, Japan}
\affiliation{National Astronomical Observatory of Japan, NINS, 2-21-1 Osawa, Mitaka, Tokyo 181-8588, Japan}

\author[0000-0002-0767-8135]{Suresh Sivanandam}
\email{}
\affil{David A. Dunlap Department of Astronomy \& Astrophysics, University of Toronto, 50 St. George Street, ON M5S 3H4, Canada}
\affil{Dunlap Institute for Astronomy \& Astrophysics, University of Toronto, 50 St. George Street, ON M5S 3H4, Canada}

\author[0000-0001-6362-0571]{Laura Flagg}
\email{}
\affiliation{Department of Astronomy and Astrophysics, The Pennsylvania State University, University Park, PA 16802, USA}
\affiliation{Center for Exoplanets and Habitable Worlds, 525 Davey Laboratory, The Pennsylvania State University, University Park, PA 16802, USA}

\author[0000-0002-4451-1705]{Adam B.~Langeveld}%
\email{}
\affiliation{School of Earth and Space Exploration, Arizona State University, 781 Terrace Mall, Tempe, AZ, 85287, USA}

\author[0000-0001-7836-1787]{Jake D. Turner}%
\email{}
\affiliation{Department of Astronomy and Carl Sagan Institute, Cornell University, Ithaca, NY 14850, USA}

\author[0000-0003-4849-9536]{Michael Balogh}%
\email{}
\affiliation{Department of Physics and Astronomy, University of Waterloo, 200 University Avenue West, Waterloo, Ontario N2L 3G1, Canada}
\affiliation{Waterloo Centre for Astrophysics, University of Waterloo, Waterloo, Ontario N2L 3G1, Canada}

\author[0000-0003-4987-6591]{Lisa Dang}
\email{}
\affiliation{Department of Physics and Astronomy, University of Waterloo, 200 University Avenue West, Waterloo, Ontario N2L 3G1, Canada}
\affiliation{Waterloo Centre for Astrophysics, University of Waterloo, Waterloo, Ontario N2L 3G1, Canada}

\author[0000-0002-1392-0768]{Luke Finnerty}
\email{}
\affiliation{Department of Astronomy, California Institute of Technology, Pasadena, CA 91125, USA}

\author[0009-0002-5701-6276]{Ying Shu}
\email{}
\affiliation{Department of Physics and Astronomy, University of Waterloo, 200 University Avenue West, Waterloo, Ontario N2L 3G1, Canada}
\affiliation{Waterloo Centre for Astrophysics, University of Waterloo, Waterloo, Ontario N2L 3G1, Canada}

\begin{abstract}
We present high-resolution, near-infrared spectroscopy of the inflated ultra-hot Jupiter TOI-1518b obtained with SPIRou/CFHT. Previous work has revealed the exceptional detectability of this planet's atmosphere, yielding signals from more than a dozen species in optical transmission and emission spectra alongside a detection of the planet's dayside atmosphere in the \textit{K}-band. Here we {contribute a new} analysis of the planet's dayside atmosphere spanning the \textit{YJHK}-bands, finding evidence for Fe, Mg, Si, and CO in emission via the cross-correlation technique. Of these, only Fe and CO are detected on multiple nights (possibly due to poor data quality on the other nights of observation), with Fe at a combined SNR of 5.5 and CO at a combined SNR of 5.4. We further investigate the planet's atmosphere through atmospheric retrievals, constraining the elemental abundances of C, O, Fe, Si, and Mg. Comparisons with models suggest that the atmosphere may be compatible with formation scenarios involving CO-related volatile enrichment, though additional observations will be needed to better constrain the planet's formation history.
\end{abstract}


\section{Introduction}
\label{sec:intro}

Ultra-hot Jupiters (UHJs; $T_\mathrm{eq} \gtrapprox 2200$ K) represent one of the most extreme outcomes of planet formation. With orbital periods of only a few days, these tidally locked gas giants have permanently irradiated daysides which can reach temperatures upwards of many thousands of Kelvin, and which are shaped by molecular dissociation and atomic ionization. On their permanently cooler nightsides, processes such as recombination, condensation, and rain-out can lead to distinct chemical compositions from their permanent daysides. Today, many questions remain regarding the compositions, thermal structures, and global circulation processes of ultra-hot Jupiters, as well as how we can use present-day observations of their atmospheres to infer their formation and evolutionary histories (for recent overviews, see \citealt{Snellen2025} or \citealt{Pelletier2026}).

In recent years, high-resolution spectroscopy at both optical and near-infrared (NIR) wavelengths has proven to be particularly powerful in characterizing these planets' atmospheres. Optical spectroscopy has yielded numerous detections of neutral and ionized atomic species such as Fe, Fe${}^+$, Ti, Ti${}^+$, Cr, Mg, and Si, among many others \citep[e.g.,][]{Hoeijmakers2019,Cont2022,Prinoth2023,Simonnin2025,Guo2026}, while near-infrared observations have provided detections of carbon- and oxygen-bearing molecules such as CO, H${}_2$O, and OH \citep[e.g.,][]{Nugroho2021,Brogi2023,Panwar2025,Choi2025,Masson2026}. More recently, NIR spectroscopy has also been used to detect both metals and C-/O-bearing species in a range of UHJs, allowing us to begin placing constraints on both the refractory and volatile inventories of these planets' atmospheres simultaneously \citep[e.g.,][]{Smith2024,Yang2025,Bazinet2025,Sanchez2026,Kanumalla2026}. This in turn can help shed light on possible formation and evolutionary pathways through comparisons with formation models which trace the expected gas-to-solid ratio throughout the protoplanetary disk \citep{Lothringer2021,Schneider2021,Chachan2023}.

With an equilibrium temperature of $T_\mathrm{eq.} \sim 2500$~K \citep{Cabot2021}, the inflated ultra-hot Jupiter TOI-1518b is a particularly amenable target for atmospheric characterization via high-resolution spectroscopy. It was discovered in 2021 by \cite{Cabot2021} using observations from the Transiting Exoplanet Survey Satellite (TESS; \citealt{tess}) and follow-up spectroscopy from the EXtreme PREcision Spectrograph (EXPRES; \citealt{expres}) at the Lowell Discovery Telescope. As reported by \cite{Cabot2021}, the planet has an inflated radius of $R_p \sim 1.875$~$R_\mathrm{J}$, is in a short ($\sim1.9$ days) misaligned orbit ($\sim240^\circ$), and exhibits a nearly grazing transit (b $\sim$ 0.9). Using the TESS and EXPRES observations from \cite{Cabot2021}, as well as spectra from the Calar Alto high-Resolution search for M dwarfs with Exoearths with Near-infrared and optical Echelle Spectrographs (CARMENES; \citealt{Quirrenbach2010}) at the Calar Alto Observatory, \cite{Watanabe2024} later reported nodal precession in the system, with the impact parameter b decreasing with db/dt $\sim-0.0116$~yr${}^{-1}$. Given that the observations presented in this work were obtained over the course of $\sim$2 weeks (see Section \ref{sec:obs} and Table \ref{tab:obs}), we do not expect this nodal precession to have any impact on our analysis.

Alongside their discovery of the planet, \cite{Cabot2021} reported a detection of Fe and a tentative detection of Fe${}^+$ in its atmosphere during transit. This was followed up on with additional high-resolution optical transmission spectroscopy from MAROON-X \citep{Seifahrt2018} at the Gemini North Observatory \citep{Simonnin2025} as well as the Potsdam Echelle Polarimetric and Spectroscopic Instrument (PEPSI; \citealt{pepsi}) at the Large Binocular Telescope \citep{Basinger2025}. Using two transits from MAROON-X, \cite{Simonnin2025} reported the detection of 14 species in transmission (Ca${}^+$, Fe${}^+$, Ti${}^+$, Ba${}^+$, Ca, Fe, Ti, Si, Mg, V, Mn, Cr, Na, and VO), 6 of which were time-resolved over the course of the transit. By comparing their detections with predictions from Global Circulation Models (GCMs), they demonstrated that strong drag is likely slowing the winds in the planet's atmosphere.

Likewise, using one transit from PEPSI, \cite{Basinger2025} reported detections of Fe and Fe${}^+$ alongside tentative detections of Cr and Ni. Through analyses of the time-resolved Fe and Fe${}^+$ signals, they reported similar wind distributions for both species. \cite{Petz2025} later observed the planet at pre- and post-eclipse orbital phases with PEPSI, detecting Fe in emission and demonstrating that there is a thermal inversion in the dayside atmosphere. They also tentatively detected Fe${}^+$, Ni, Mg, and Cr, noting a lower-than-expected velocity for the latter.

More recently, \cite{Finnerty2026} observed the post-eclipse dayside of TOI-1518b in the near-infrared using observations from the Keck Planet Imager and Characterizer (KPIC; \citealt{kpic}) at the Keck Observatory. They detected the planet's atmosphere at a signal-to-noise ratio (SNR) of 7.1, noting that the detection was largely driven by ${}^{12}$CO but that a template for H${}_2$O did produce a weak, offset feature. Through atmospheric retrievals, they also confirmed that the data prefer a strong thermal inversion, in line with the results from \cite{Petz2025}.

{Here we present an independent} analysis of high-resolution, near-infrared spectroscopy of the dayside atmosphere of TOI-1518b obtained with the SPectropolarimètre InfraROUge (SPIRou; \citealt{spirou}) at the Canada-France-Hawaiʻi Telescope (CFHT). With a high spectral resolution $\sim$70,000 and a broad near-infrared wavelength coverage from 0.95 to 2.35 microns, SPIRou is well suited to searching for carbon- and oxygen-bearing species in exoplanet atmospheres \citep[e.g.,][]{Deibert21,Boucher2021,Pelletier2021,Boucher2023} as well as searching for refractory species in ultra-hot Jupiters in particular \cite[e.g.,][]{Yang2025}. We focus our search on both volatile and refractory species, and through a cross-correlation analysis, we find evidence for Fe, Mg, Si, and CO in emission. We further characterize the planet's atmosphere through an atmospheric retrieval, again finding evidence for Fe, Si, Mg, and CO, and obtaining constraints on atmospheric abundance ratios. Finally, we place TOI-1518b into context with previous work on this system, and investigate its atmospheric dynamics and possible formation scenarios. Our results position TOI-1518b as an excellent candidate for follow-up observations in the near-infrared.

This paper will proceed as follows. In Section \ref{sec:obs}, we present the SPIRou/CFHT observations analyzed in this work. Our data reduction process is detailed in Section \ref{sec:reduc}, and our analysis methods are outlined in Section \ref{sec:analysis}. We present our results in Section \ref{sec:results}, followed by a discussion in Section \ref{sec:discussion}. We conclude in Section \ref{sec:conclusions}, and our appendices follow.

\section{Observations}
\label{sec:obs}

We observed the dayside atmosphere of TOI-1518b over the course of 3 nights using SPIRou at CFHT. The observations presented here were obtained under the CFHT queue program 22BC20 (PI: Deibert). Raw and reduced data products are available under this program ID on the Canadian Astronomy Data Centre (CADC), and any additionally processed data products described in this paper are available upon request. 

\begin{figure}
    \centering
    \includegraphics[]{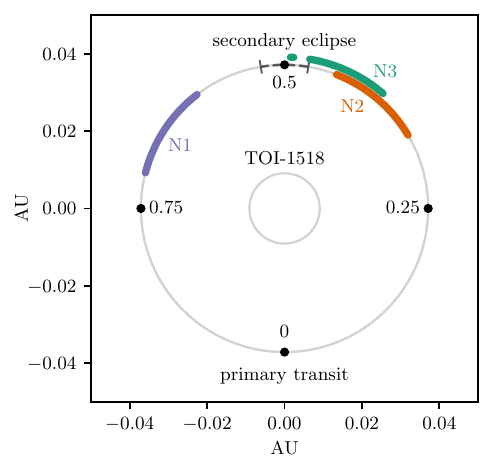}
    \caption{An overview of the orbital phases covered by these observations. The planetary orbit is shown from above; the host star, planet, and orbit are drawn to scale. The gap in observing coverage on N3 due to fog is visible, and the location of secondary eclipse is marked.}
    \label{fig:orbital}
\end{figure}

Details of the observations are summarized in Table \ref{tab:obs}, and a visualization of the orbital phase coverage is displayed in Figure \ref{fig:orbital}, with the phases calculated using the planetary system parameters in Table \ref{tab:params}. For each observing block, we set the exposure time to 200s; with overheads of $\sim$28s per exposure, this resulted in a cadence of $\sim$228s. The target was observed continuously throughout each observing block. The observations covered pre-eclipse (and during eclipse) orbital phases of 0.34 -- 0.49, and post-eclipse orbital phases of 0.60 -- 0.71, lasting a combined total of 13.9h.

\begin{deluxetable*}{c l c c c c c c c c}
\label{tab:obs}
\tablecaption{Summary of SPIRou/CFHT observations of TOI-1518b.}
\tablehead{%
    \colhead{{Night}} &
    \colhead{Date (UT)} & \colhead{$N_\text{spec.}$\tablenotemark{a}} & \colhead{$t_\text{exp.}$ (s)} & \colhead{Time (hr)} & \colhead{Phase Coverage} & \colhead{Airmass Variation\tablenotemark{b}} & \colhead{SNR Variation\tablenotemark{c}} & \colhead{$n_\mathrm{PC}$\tablenotemark{d}}  &
    \colhead{Used in Analysis?\tablenotemark{e}}
    }
\startdata
{N1} & 07 Nov.\ 2022 & 79 & 200  & 4.9 & 0.60 -- 0.71  & 1.56 -- 1.48 -- 1.78  & 18.13 -- 64.09 & 5 & N  \\
{N2} & 16 Nov.\ 2022 & 79 & 200  & 4.9 & 0.34 -- 0.44  & 1.51 -- 1.48 -- 1.94  & 44.03 -- 62.63 & 3 & Y  \\
{N3} & 18 Nov.\ 2022 & 67 & 200  & 4.1 & 0.39 -- 0.49  & 1.50 -- 1.48 -- 2.01  & 6.38 -- 65.03 & 2 & Y \\
\enddata
\tablenotetext{a}{Refers to the total number of spectra obtained before any were excluded from the analysis.}
\tablenotetext{b}{Refers to the airmass at the start of the observations -- minimum airmass -- airmass at the end of the observations.}
\tablenotetext{c}{Refers to the minimum and maximum median SNR across all orders. Note that this is before we have excluded any spectra due to poor data quality.}
\tablenotetext{d}{Refers to the number of principal components (PCs) removed for each night. Note that while N1 was not used in our main analysis and did not yield any detections due to its low SNR, we did run our full cross-correlation analysis on this dataset.}
\tablenotetext{e}{Refers to whether the analysis was used in our fiducial analysis. Note that we ran our analysis on every night for posterity, hence why all three nights are listed in this table.}
\end{deluxetable*}

\begin{deluxetable*}{l c c c}
\label{tab:params}
\tablecaption{Planetary system parameters used in this work.}
\tablehead{%
    \colhead{Parameter} &
    \colhead{Symbol (unit)} &
    \colhead{Value} &
    \colhead{Reference}
    }
\startdata
\textbf{Stellar Parameters} & & & \\
\hline
Host star spectral type
    & \nodata
    & F0
    & \cite{Cabot2021} \\
Stellar effective temperature
    & $T_{\mathrm{eff}}$ (K)
    & $7299^{+98}_{-100}$
    & \cite{Cabot2021} \\
Stellar radius
    & $R_\star$ ($R_\odot$)
    & $1.942 \pm 0.043$
    & \cite{Cabot2021} \\
Stellar mass
    & $M_\star$ ($M_\odot$)
    & $1.88^{+0.13}_{-0.12}$
    & \cite{Cabot2021} \\
\hline
\textbf{Orbital and Planetary Parameters} & & & \\
\hline
Orbital period
    & $P$ (days)
    & $1.90261131 \pm 0.00000043$
    & \cite{Simonnin2025} \\
Mid-transit time
    & $T_0$ (BJD$_{\mathrm{TDB}}$)
    & $2459983.791942 \pm 0.000066$
    & \cite{Simonnin2025} \\
Inclination
    & $i$ (deg)
    & $77.626 \pm 0.097$
    & \cite{Simonnin2025} \\
Semi-major axis
    & $a$ (au)
    & $0.03712 \pm 0.00082$
    & \cite{Simonnin2025} \\
Planetary radius
    & $R_p$ ($R_{\mathrm{J}}$)
    & $1.878 \pm 0.042$
    & \cite{Cabot2021} \\
Planetary mass
    & $M_p$ ($M_{\mathrm{J}}$)
    & $1.83 \pm 0.47$
    & \cite{Simonnin2025} \\
Expected planetary orbital velocity\tablenotemark{a}
    & $K_p$ (km\,s$^{-1}$)
    & $207.32 \pm 4.51$
    & \cite{Simonnin2025} \\
Systemic velocity 
    & $V_\mathrm{sys}$ (km\,s$^{-1}$)
    & $-13.94 \pm 0.17$
    & \cite{Cabot2021} \\
\hline
\multicolumn{2}{l}{\textbf{Adopted Temperature-Pressure Profile\tablenotemark{b}}} & & \\
\hline
Infrared mean opacity
    & $\log_{10}(\kappa_{\mathrm{IR}}/
      \mathrm{cm^2\,g^{-1}})$
    & $-1.5$
    & \cite{Finnerty2026} \\
Visible-to-infrared opacity ratio
    & $\log_{10}\gamma$
    & $1.1$
    & \cite{Finnerty2026} \\
Internal temperature
    & $T_{\mathrm{int}}$ (K)
    & $290$
    & \cite{Finnerty2026} \\
Irradiation temperature
    & $T_{\mathrm{irr}}$ (K)
    & $2420$
    & \cite{Finnerty2026} \\
\enddata
\tablenotetext{a}{Refers to the theoretical planetary orbital velocity calculated by \cite{Simonnin2025} using the updated ephemeris derived in their work.}
\tablenotetext{b}{Parameters describing the temperature-pressure (T-p) profile used to generate the initial models for our cross-correlation analysis (see Section \ref{subsec:models}). Note that we later retrieved a T-p profile directly from the data.}
\end{deluxetable*}

The first two visits (hereafter referred to as N1 and N2) contained 79 spectra each obtained over the course of 4.9 hours, while the third visit (hereafter referred to as N3) was affected partway through by high levels of fog which forced the observer on duty to pause the observations. This visit therefore consisted of only 67 spectra, lasting 4.1 hours in total. We note that the final spectrum obtained before the observer paused the observations had an average SNR of only 6.38, presumably due to increasing levels of fog at the summit. We therefore discarded this spectrum from our analysis, leaving us with 66 usable spectra from N3. The observations resumed after the fog had cleared, but the planet had already entered secondary eclipse at this point. The final 3 spectra obtained during the third visit therefore provided us with a reference stellar spectrum only, and were not used to search for the planetary signal. 

\begin{figure*}
    \centering
    \includegraphics[]{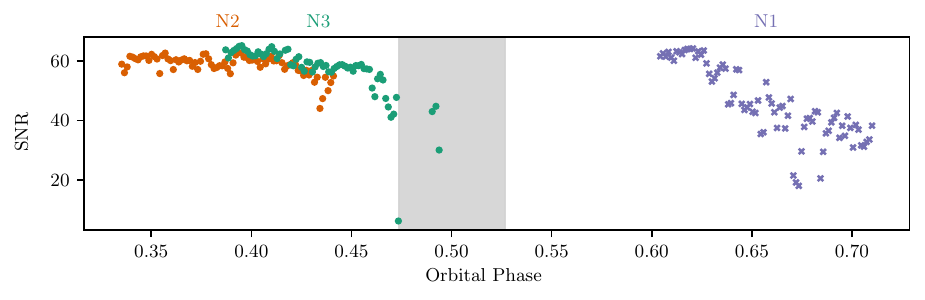}
    \caption{The median SNR across all orders for the three nights of observations. The orbital phases corresponding to secondary eclipse are marked by the shaded grey region. The nights used in our fiducial analysis are marked by circles, while the night excluded from our fiducial analysis (N1) is marked by `x's. The SNR decreased steadily during N1 (purple) due to increasing levels of fog, the SNR was generally stable on N2 (orange), and the SNR decreased suddenly before secondary eclipse on N3 (green), also due to fog. Note that this plot includes all spectra before any were removed due to poor data quality, and the median SNR is calculated before any masking was applied.}
    \label{fig:snr}
\end{figure*}

In general, the observing conditions were best on the second night, as seen from the average SNR values in Table \ref{tab:obs} and Figure \ref{fig:snr}. The first night of observations was also impacted by heavy fog early into the observing sequence; while the telescope was able to remain open, the data quality suffered from these poor observing conditions and the majority of spectra obtained had low SNRs (see Figure \ref{fig:snr}). Due to this, we discarded this night from our main analysis. We note that we did carry out our full cross-correlation analysis on this dataset for posterity, but it did not yield any planetary signals.

\section{Data Reduction}
\label{sec:reduc}

\begin{figure*}
    \centering
    \includegraphics[]{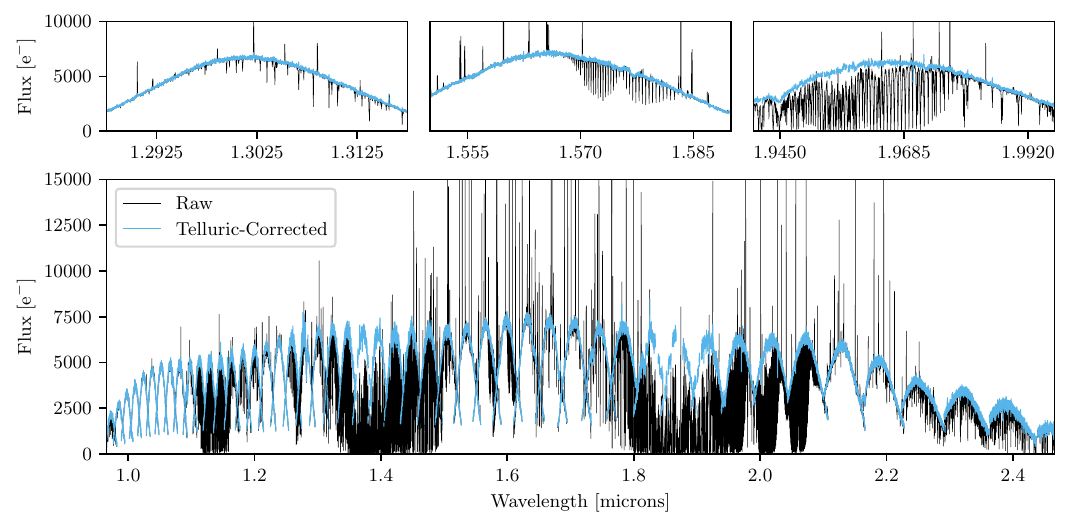}
    \caption{An example raw SPIRou spectrum from our second night of observations shown in black, with the \texttt{APERO}-corrected spectrum over-plotted in blue. The full spectrum is plotted in the bottom panel, and zoom-ins on different regions of the spectrum are plotted in the top panels. Heavy telluric contamination is visible where the flux drops to zero, while the OH airglow discussed in Section \ref{subsec:oh} is visible as emission features throughout the spectrum.}
    \label{fig:raw_spectrum}
\end{figure*}

The data were initially reduced by CFHT using \texttt{APERO} (A PipelinE to Reduce Observations; \citealt{Cook2022}). Briefly, \texttt{APERO} wavelength-calibrates the data, extracts the spectra from the \texttt{FluxA} and \texttt{FluxB} science fibers, combines the flux into a \texttt{FluxAB} spectrum, and outputs 2D order-by-order data products each containing 49 spectral orders (the *e.fits files). \texttt{APERO} also provides telluric-corrected data products (the *t.fits files) via analyses of telluric standard stars combined with atmospheric transmission models from TAPAS (Transmissions Atmosphériques Personnalisées pour l'AStronomie; \citealt{tapas}). An example spectrum before and after the \texttt{APERO} correction is shown in Figure \ref{fig:raw_spectrum}. For our analysis we followed \cite{Boucher2021,Boucher2023} in using these telluric-corrected data products with additional telluric corrections applied, as described below. We note that \cite{Boucher2023} investigated the differences between applying the PCA directly on the original data products versus applying the PCA on the telluric-corrected data products, finding the latter to yield improved results on SPIRou observations while still robustly removing any remaining telluric contamination.

After retrieving the \texttt{APERO} data products, we made use of \texttt{STARSHIPS} (Spectral Transmission And Radiation Search for High resolutIon Planet Signal; e.g., \citealt[][]{Boucher2021,Boucher2023,Mraz2024,Bouchy2025,Shu2026}) to correct for stellar absorption and any remaining telluric absorption. We carried this reduction out separately for each night in order to account for differing observing conditions. As outlined in \cite{Boucher2023}, \texttt{STARSHIPS} first masks bad pixels in the telluric-corrected, blaze-normalized data products from \texttt{APERO}. Following this, the spectra are continuum-normalized and shifted to the stellar rest frame. An initial telluric correction is provided through masking deep telluric lines. We found that applying a more aggressive masking in the heavily contaminated \textit{K}-band improved our detection capabilities. We therefore used a threshold of 20\% transmission to identify deep tellurics in the \textit{YJH}-bands, and a more aggressive 50\% transmission to identify deep tellurics in the \textit{K}-band. In both cases, the mask was expanded on either side of each identified feature until the telluric transmission recovered above 95\%; the mask widths therefore varied for individual features. On average across the three nights of observations, the median mask widths were 3 pixels ($\sim$6.8 km~s${}^{-1}$) in the \textit{YJH}-bands and 12 pixels ($\sim$26.6 km~s${}^{-1}$) in the \textit{K}-band.

Following this masking process, \texttt{STARSHIPS} creates and removes a reference stellar spectrum using an average across all spectra. A Principal Component Analysis (PCA) is then used to remove any remaining stellar or telluric contamination in the stellar rest frame. As an initial telluric correction has already been applied through \texttt{APERO}, it is likely that fewer principal components (PCs) need to be removed as compared to analyses which correct for tellurics using PCA-based methods only. In our case, the numbers of PCs removed on each night are listed in Table \ref{tab:obs}. We chose these values by injecting model atmospheres for Fe and CO into the data at the expected planetary velocity, and running a grid of reductions with PCs ranging from 0 to 8. We then re-ran our analysis (see Section \ref{subsec:xcorr}) for each model-injected dataset, comparing these results to the real data via the $\Delta$CCF technique \citep[e.g.,][]{Spring2022,Holmberg2022,Cheverall2023}. Briefly, this technique involves choosing the optimum number of PCs to be removed by maximizing the peak detection significance in the quantity $\Delta$CCF = CCF${}_\mathrm{injected}$ - CCF${}_\mathrm{observed}$. Here CCF${}_\mathrm{observed}$ refers to the cross-correlation functions (CCFs) created when correlating our original data with model spectra, while CCF${}_\mathrm{injected}$ refers to the CCFs created when correlating model-injected versions of our data with the same model spectra. To calculate the SNR of the $\Delta$CCF product, the signal comes from the $\Delta$CCF map directly, while the noise comes from the original data, CCF${}_\mathrm{observed}$. This is in contrast to reduction processes which optimize the number of PCs to be removed on a model-injected version of the data directly, or by maximizing the strength of a potential planetary signal in the original data. \cite{Cheverall2023} demonstrated that this method is more robust against biases due to noise and/or spurious signals. 

While a signal was present at the expected planetary location for both Fe and CO regardless of the exact reduction parameters (see Appendix \ref{app:grid}), we found that the two species preferred different numbers of PCs on different nights. While we could perhaps remove different numbers of PCs for different species (as in, e.g., \citealt{Cheverall2026}), we instead removed the lowest number of PCs suggested by the $\Delta$CCF analysis on each night so as to avoid potentially over-fitting on noise. As detailed in Table \ref{tab:obs}, we removed 5 PCs on N1 (which had the lowest SNR and was most heavily affected by fog, and therefore ultimately not used in our main analysis; see Figure \ref{fig:snr}), 3 PCs on N2, and 2 PCs on N3. Figure \ref{fig:deltaCCF} shows the results of the $\Delta$CCF analysis for each night. In Appendix \ref{app:grid}, we demonstrate that our results are largely robust against the exact number of PCs removed.

\begin{figure*}
    \centering
    \includegraphics[]{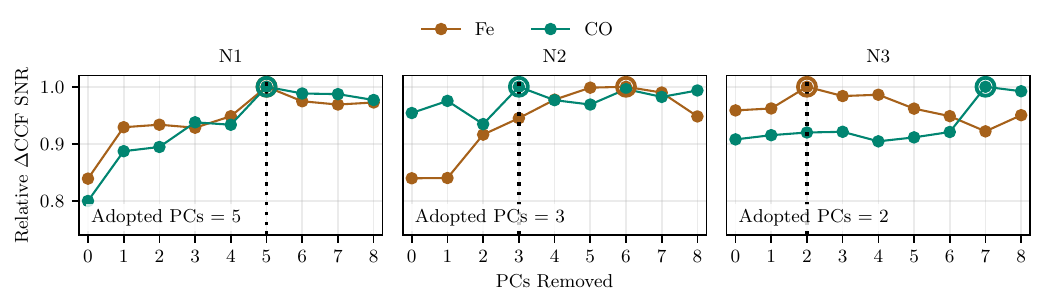}
    \caption{The results of the $\Delta$CCF analysis for Fe (brown) and CO (green) for our three nights of observations. Note that we carried the analysis out on N1 despite the low data quality, and despite the fact that it did not yield any planetary signals. The peak SNR for each species is circled, and the vertical dashed black line shows the number of PCs ultimately removed for each night. Fe and CO agree on 5 PCs for N1, but on N2 and N3 the results differ. In these cases we chose to apply the lowest number of PCs suggested in order to avoid over-fitting the data.}
    \label{fig:deltaCCF}
\end{figure*}

\subsection{OH Airglow}
\label{subsec:oh}
After reducing the data as described above, we found that the residual spectra contained additional contamination due to OH airglow from the Earth's atmosphere even after the \texttt{APERO} correction. This was most prominently seen when cross-correlating our data with our OH model, which resulted in a residual feature that traced the Earth's velocity. An example of this is shown in Figure \ref{fig:oh} of Appendix \ref{app:oh}. Because this airglow contamination is a residual feature after the attempted modeling of OH emission by \texttt{APERO}, and because it can be rapidly varying, it is not well-removed by the PCA.

To better quantify the extent of this contamination, we first ran a leave-one-out order analysis and repeated our cross-correlations, finding that the contamination was largely limited to the 26th to 38th orders of the data. We then followed e.g., \cite{Mansfield24} in masking out the region of the data ($\pm12$ km~s${}^{-1}$) impacted by OH emission in our cross-correlation maps for those orders prior to shifting to the planetary frame. The results are presented in Appendix \ref{app:oh}. In the case of our atmospheric retrievals (see Section \ref{subsec:retrievals}), our velocity priors are entirely outside the velocity track traced by the spurious OH feature.

As a robustness test, we also investigated the impact of running the PCA in the telluric rest frame (rather than the stellar rest frame) in order to correct for the OH airglow emission (which is caused by the Earth's atmosphere and therefore present in the telluric rest frame). We found that this process yielded essentially identical detection significances for the species detected in our analysis, while not substantially changing or reducing the residual OH feature. We therefore retained the stellar-frame PCA for our fiducial analysis in order to remain consistent with the \texttt{STARSHIPS} procedure presented in \cite{Boucher2021,Boucher2023}.

The persistence of this feature is perhaps unsurprising, as NIR OH airglow can exhibit rapid variations which are not well-captured by PCA \citep[e.g.,][]{Davies2007}. While SPIRou's provided sky corrections rely on a PCA run on a library of observed sky spectra, previous studies have found OH emission to persist at the $\sim$1\% level for some lines even after this correction \citep[][]{Allart2023}. Analyses with other NIR instruments (e.g., IGRINS at Gemini South) have also reported residual OH emission that persists beyond singular value decomposition (SVD) detrending, and which must be masked out in the final analysis \citep{Mansfield24}. In line with these results, we found that the OH feature persisted regardless of the reference frame used, suggesting that it may be driven primarily by rapid variability that is not well-captured by the PCA. Future observations with SPIRou (which does not have a simultaneous sky fiber) may benefit from obtaining sky spectra immediately before and after the observations. 

\section{Analysis}
\label{sec:analysis}

\subsection{Atmospheric Models}
\label{subsec:models}

To search for emission from the planet's atmosphere, we first created a suite of atmospheric models using version 3 of \texttt{petitRADTRANS} \citep{petitradtrans}. To do this, we made use of the posterior-median four-parameter Guillot \citep{Guillot2010} temperature-pressure (T-p) profile from the chemical equilibrium retrieval of \cite{Finnerty2026}; the adopted parameters are listed in Table \ref{tab:params}. Using this T-p profile, we ran the \texttt{FastChem} equilibrium chemistry code \citep{Stock18} to generate abundances as a function of pressure, then used these abundances in \texttt{petitRADTRANS} to generate template spectra for a range of atmospheric species. The templates included Rayleigh scattering by H${}_2$ and He, collision-induced absorption from H${}_2$-H${}_2$ and H${}_2$-He pairs, and H${}^-$ continuum opacity, and were run for 100 atmospheric layers with pressures ranging from $10^{-6}$ to $10^2$ bar. Each template was then scaled by a blackbody matching the effective temperature of the host star (7299~K; \citealt{Cabot2021}). We generated templates in this way for CO, H${}_2$O, OH, Ca, Cr, Fe, Mg, Si, Ti, and V, using the abundances calculated from \texttt{FastChem}. We used the HITEMP line lists for CO and OH \citep{Rothman2010}, the ExoMol POKAZATEL line list for H$_2$O \citep{Polyansky2018}, and the Kurucz\footnote{\url{http://kurucz.harvard.edu/}} atomic line lists for Ca, Cr, Fe, Mg, Si, Ti, and V. Note that each of these templates consists of a single species embedded in the atmosphere. Example templates for CO, Fe, Mg, and Si are plotted in Figure \ref{fig:models} in Appendix \ref{app:models}.

Before cross-correlating the models with our data (see below), we applied a rotational broadening kernel with $v_\mathrm{rot}\sin i = 5$ km s${}^{-1}$ to account for the planet's rotation, and convolved the models with an average instrumental profile matching SPIRou's resolution (4.68 km s${}^{-1}$).

{Following our atmospheric retrieval analysis (see Section \ref{subsec:retrievals}) we also created updated versions of our models using our retrieved T-p profile and atmospheric abundances and repeated our cross-correlation analysis with these retrieval-informed templates.}

\subsection{Cross-Correlation Analysis}
\label{subsec:xcorr}

We first searched for atmospheric emission using the Doppler cross-correlation technique \citep[e.g.,][]{Snellen2010}. Briefly, this involves Doppler-shifting our template spectra across a range of radial velocity offsets (RVs) and cross-correlating them with our observations at every orbital phase, where the observations have been shifted into the stellar rest frame (i.e., corrected for the barycentric Earth radial velocity (BERV) and the systemic velocity $V_\mathrm{sys}$). A strong planetary signal may be visible in the resulting cross-correlation map as a portion of a sinusoidal curve corresponding to the planetary orbit; however, this feature is not always strong enough to be seen by eye. In order to boost the strength of any signals present, we therefore phase-fold and sum the cross-correlation functions (CCFs) across a range of Keplerian velocities ($K_p$). A strong planetary signal may then be visible as a peak in the $K_p$-RV map.

We passed the models we generated with \texttt{petitRADTRANS} to the cross-correlation framework in \texttt{STARSHIPS}, using radial velocities ranging from $-450$ to 450 km s${}^{-1}$ and Keplerian orbital velocities ranging from 0 to 400 km s${}^{-1}$. 
We quantified the strength of a potential planetary signal by dividing out the standard deviation of off-peak CCF values in the coadded CCF map, with the off-peak region defined as velocities outside $\pm$15 km s${}^{-1}$ of the correlation peak. To determine the velocity locations of detected species, we fit Gaussians to the peak signals in the $K_p$-RV maps. The uncertainties of the recovered velocities are estimated from the Gaussian fits.

\subsection{Atmospheric Retrievals}
\label{subsec:retrievals}

In addition to the cross-correlation analysis, we investigated the planet's atmosphere through atmospheric retrievals using the retrieval framework from \texttt{STARSHIPS} (which in turn uses forward modelling from \texttt{petitRADTRANS}). We made minor updates to the \texttt{STARSHIPS} retrieval framework in order to be compatible with version 3 of \texttt{petitRADTRANS}; these updates included changing syntax in the code and model generation process in order to accept new function names and formats used in version 3, and are available on our fork of the \texttt{STARSHIPS} GitHub repository\footnote{\url{https://github.com/emilydeibert/starships/tree/prt3-retrieval}}. We ran the retrieval analysis on N2 and N3 only, as N1 suffered from poor data quality. We note that we did run pilot retrievals on the full dataset (N1+N2+N3), but found that the constraints were considerably worse than N2+N3, which is expected given the low SNR and lack of detections on N1. We therefore only used N2 and N3 in our fiducial retrieval analysis, as described below. We note as well that we also ran separate, fully converged retrievals on N2 (in order to determine whether the noisier N3 data helped or hindered our results), and found the results to be largely consistent with the N2+N3 retrievals, with the latter providing stronger constraints on retrieved parameters.

We ran both a free-chemistry retrieval (where the abundances of individual species are assumed to be constant with altitude, and vary independently of one another) and a chemical equilibrium retrieval (where individual abundances are determined via equilibrium chemistry calculations). In both cases, the retrievals performed a Markov Chain Monte Carlo (MCMC) fit to the data. 
At each step, a forward model was generated with \texttt{petitRADTRANS}, Doppler-shifted to a given set of $K_p$ and RV values, and filtered with the same principal component basis that had previously been fit on the N2 and N3 datasets. These bases were held fixed throughout the retrieval, so that the models underwent the same processing and subsequent attenuation/distortion as the planetary signal in the data. Following \cite{Brogi2019,Gibson2020,Boucher2023}, the following high-resolution likelihood function was then evaluated for each step:

\begin{equation}
    \ln \mathcal{L} = - \frac{N}{2} \ln \left( \frac{\chi^2}{N} \right),
    \label{eq:loglike}
\end{equation}

where

\begin{equation}
    \chi^2 = \sum_i \frac{\left( f_i - m_i \right)^2}{\sigma_i^2},
\end{equation}

{and $f_i$, $m_i$, and $\sigma_i$ are the reduced data, processed/filtered model, and uncertainties, respectively, and $N$ is the number of unmasked data points. We adopted the logarithmic likelihood prescription of \citet{Brogi2019}, with pixel-dependent uncertainty weighting similar to that described by \citet{Gibson2020}. In particular, \texttt{STARSHIPS} estimates the uncertainties at each wavelength pixel within each spectral order from the temporal standard deviation of the reduced spectra. These uncertainties are then multiplied by an exposure- and order-dependent scaling factor, estimated from the relative photon noise, to account for variations in the noise between exposures. The likelihood therefore incorporates pixel-dependent uncertainties rather than a single average uncertainty per spectral order. The noise-weighted residual contributions are summed across the selected pixels, spectral orders, and exposures before evaluating Equation \ref{eq:loglike}.} \cite{Boucher2023} demonstrated that this yields similar results to the uncertainty estimation process described in \cite{Gibson2020}. 

Note that \texttt{STARSHIPS} also allows for a scaling factor $\alpha$ to be included in the likelihood function, but for the purposes of our analysis, we followed e.g., \cite{Boucher2023} and \cite{Shu2026} in keeping $\alpha$ fixed to 1 in order to avoid additional degeneracy (as $\alpha$ can be correlated with abundances and $T_\mathrm{eq}$). As an additional robustness test, we evaluated the likelihood over $\alpha$ values ranging from $-2$ to $+2$ for representative atmospheric solutions, finding that the likelihood was maximized at $\alpha = 1$ in all cases.  

For the atmospheric models, we assumed a Guillot T-p profile \citep{Guillot2010} where we allowed the equilibrium temperature, log infrared opacity, and log optical-to-infrared opacity to vary, but kept the internal temperature $T_\mathrm{int}$ fixed at 290~K (based on the results of \citealt{Finnerty2026}) and $P_0$ fixed at 0.01 bar. The other parameters used in the retrievals, along with their priors, are listed in Table \ref{tab:retrievals}.

In the case of the chemical equilibrium retrieval, we calculated chemical equilibrium abundances using \texttt{FastChem} \citep{Stock18}. We retrieved elemental abundances for carbon, oxygen, iron, magnesium, and silicon relative to solar (i.e., [X/H]), and then computed species abundances self-consistently as a function of pressure and temperature. {The priors for each element are listed in Table \ref{tab:retrievals}; while we initially used uniform bounds of $\mathcal{U}(-3, 3)$ for all elements, we later extended the upper and lower bounds for C and Mg respectively in order to avoid truncating their posteriors.} Our chemical equilibrium setup assumes gas-phase chemical equilibrium, {accounting for the temperature- and pressure-dependent partitioning of elements between atomic, molecular, and ionized species. The resulting abundances of the species included in our forward model were then used to calculate their opacities with \texttt{petitRADTRANS}. We note, however, that our model does not include the effects of condensation, rainout, or horizontal atmospheric transport, all of which can alter the gas-phase composition of the observable atmosphere. While these effects could therefore have an impact on our retrieved abundances if present in the planet's atmosphere, including them is beyond the scope of the present work. We discuss the impact of these assumptions on our inferred elemental abundances and formation interpretation in Section \ref{subsec:abundances}.}

We ran the retrievals using \texttt{emcee} \citep{emcee} initialized with 96 walkers and discarded the first 500 steps as burn-in. The final free-chemistry and chemical equilibrium chains contained 29,338 and 26,000 retained sampling steps per walker, respectively. We assessed sampling convergence using the walker acceptance fractions, integrated autocorrelation times, and the stability of the marginalized posteriors throughout the chains. In particular, we allowed all parameters to reach $>$50 integrated autocorrelation times ($>50\tau$). The free-chemistry retrieval reached $N/\tau_\mathrm{max} = 56.2$, while the chemical equilibrium retrieval reached $N/\tau_\mathrm{max} = 50.4$.

\section{Results}
\label{sec:results}

\subsection{Cross-Correlation Analysis}
\label{sec:ccf-results}
\begin{figure*}
    \centering
    \includegraphics[]{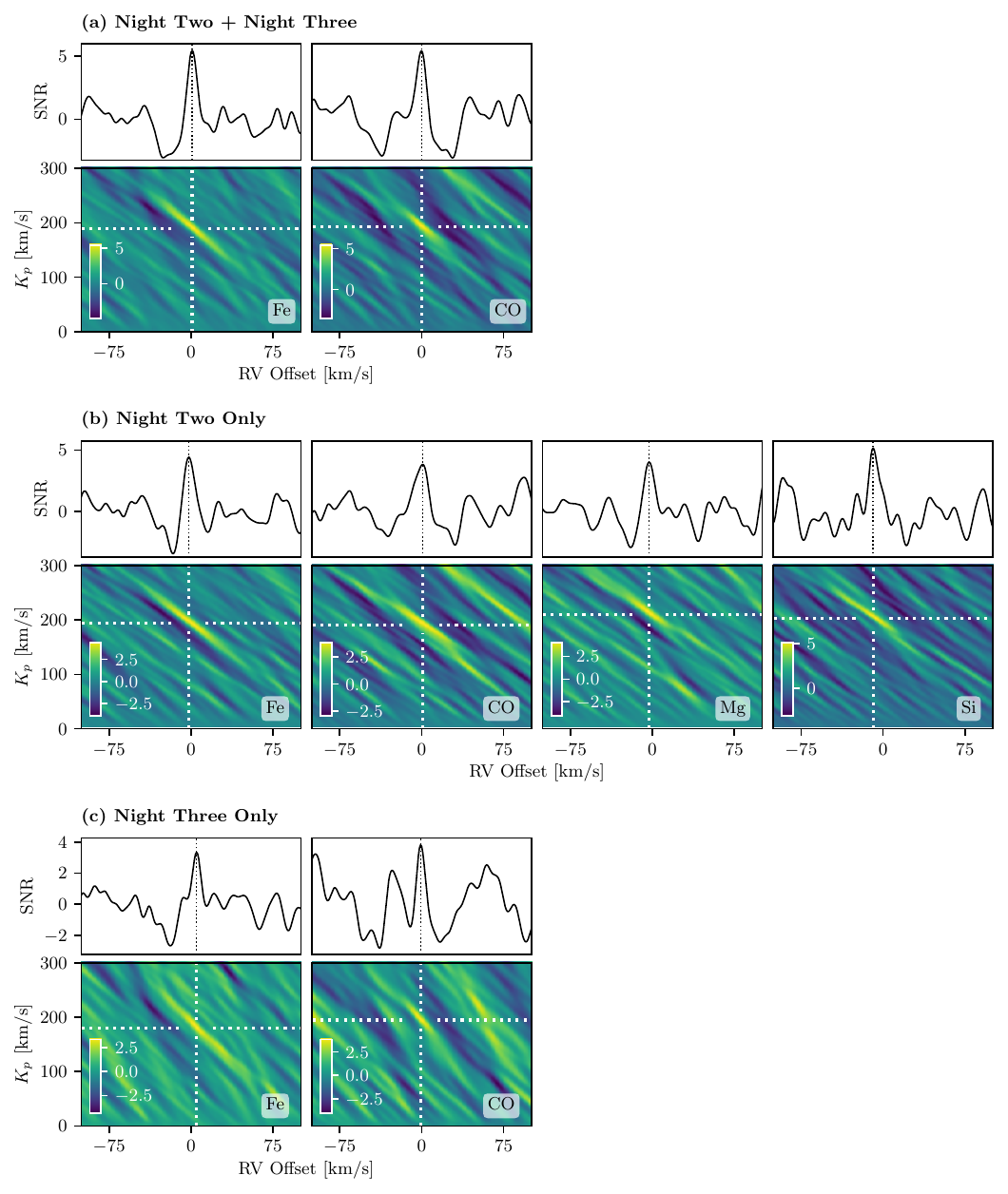}
    \caption{The results of the cross-correlation analysis. \textbf{(a)} shows the results for N2 and N3 combined, \textbf{(b)} shows the results for N2 only, and \textbf{(c)} shows the results for N3 only. In each subplot, the bottom row shows the 2D $K_p$-RV maps with the peak correlation signal marked by dashed white lines and the species indicated in the bottom right, while the first row shows 1D slices at the peak $K_p$ value for each $K_p$-RV map. The inset colorbars indicate the SNR of the $K_p$-RV map (equivalent to the y axis of the first row of plots). The 1D slices are plotted on the same y-scale.}
    \label{fig:ccf-results}
\end{figure*}

Through the cross-correlation analysis, we find evidence for Fe, CO, Mg, and Si in emission in the planet's dayside atmosphere. A summary of our detections is presented in Table \ref{tab:detections}. In particular, we detect Fe at SNR~=~5.5 and CO at SNR~=~5.4 when nights two and three are combined (see the top panel of Figure \ref{fig:ccf-results}). Both species also show peaks in the $K_p$-RV maps of the individual nights (see the middle and bottom panels of Figure \ref{fig:ccf-results}). In the second night of observations, we also find evidence for Mg at SNR = 4.0 and Si at SNR = 5.2 (see the middle panel of Figure \ref{fig:ccf-results}). However, these signals are not recovered on N3, likely due to the lower data quality of N3 as well as the fact that N3 had fewer spectra.

\begin{deluxetable*}{l c c c c}
\label{tab:detections}
\tablecaption{Summary of CCF results.}
\tablehead{%
    \colhead{Species} & \colhead{Night(s)} & \colhead{Peak SNR} & \colhead{RV Offset Fit (km s${}^{-1}$)} & \colhead{$K_p$ Fit (km s${}^{-1}$)}
    }
\startdata
Fe & N2 + N3 & 5.5 & $1.43 \pm 5.08$ & $190.56 \pm 8.69$ \\
CO & N2 + N3 & 5.4 & $-1.18 \pm 5.17$ & $190.36 \pm 10.17$ \\
\hline
Fe & N2 & 4.4 & $-1.34 \pm 4.47$ & $196.35 \pm 8.33$ \\
Mg & N2 & 4.0 & $-2.56 \pm 4.46$ & $212.51 \pm 11.74$ \\
Si & N2 & 5.2 & $-8.13 \pm 6.92$ & $204.75 \pm 7.35$ \\
CO & N2 & 3.8 & $-1.47 \pm 7.55$ & $186.35 \pm 11.62$ \\
\hline
Fe & N3 & 3.3 & $4.89 \pm 3.61$ & $179.24 \pm 9.42$ \\
CO & N3 & 3.8 & $-0.68 \pm 3.52$ & $195.41 \pm 8.29$ \\
\enddata
\end{deluxetable*}

{We also cross-correlated our observations with models informed by the results of our atmospheric retrievals (see Section \ref{subsec:retrieval-results}), as described in Section \ref{subsec:models}. The results are presented in Appendix \ref{app:retrieval-ccf}. Using these models, we detect Fe at SNR = 6.4 and CO at SNR = 5.5 when nights two and three are combined.}

The remaining species (H${}_2$O, OH, Ca, Cr, Ti, and V) did not yield candidate signals in any of the three nights of observation. The results are shown in Figure \ref{fig:non-detecs} in Appendix \ref{app:non-detects}. The first night of observations also did not yield any detections of any species. This is likely due to the low data quality of N1 (see Figure \ref{fig:snr}), though we note that N1 is also further from secondary eclipse than N2 and N3 and thus may not be tracing the same region of the atmosphere. Additional observations post-eclipse will be needed to confirm the presence of the candidate Fe, CO, Mg, and Si signals we detect pre-eclipse.

To further investigate these non-detections, we carried out model injection/recovery tests by injecting our model spectra into our data at an offset RV ($+60$ km s${}^{-1}$), so as to avoid boosting any weak planetary signals present. The results are shown in Figure \ref{fig:injections} in Appendix \ref{app:non-detects}. Interestingly, we found that we were only able to tentatively recover the injected CO model in nights two and three at a SNR $\sim$3--4, and were unable to significantly recover the other injected models. These results could indicate that the line contrast of our model spectra provide a poor match to our observations. This is perhaps unsurprising, as our adopted T-p profile (see Table \ref{tab:params}) is cooler and has a slightly weaker inversion than that favoured by our retrievals (see Section \ref{subsec:retrieval-results}).

\subsection{Atmospheric Retrievals}
\label{subsec:retrieval-results}

The results of our atmospheric retrievals are presented in Figures \ref{fig:freecorner} and \ref{fig:chemeqcorner} in Appendix \ref{app:corner}, as well as Figure \ref{fig:free_vs_chemeq}, and the posteriors are listed in Table \ref{tab:retrievals}.

\begin{deluxetable*}{l c c c}
\label{tab:retrievals}
\tablecaption{Parameters, priors, and results for the two retrieval analyses.}
\tablehead{%
    \colhead{Parameter} &
    \colhead{Symbol (unit)} &
    \colhead{Prior} &
    \colhead{Retrieved Median}
    }
\startdata
\textbf{Free-Chemistry Retrieval} & & & \\
\hline
Log VMR of CO
    & $\log_{10}\mathrm{VMR}_\mathrm{CO}$
    & $\mathcal{U}$($-12$, $-0.5$)
    & $-1.82^{+0.88}_{-1.01}$ \\
Log VMR of Fe
    & $\log_{10}\mathrm{VMR}_\mathrm{Fe}$
    & $\mathcal{U}$($-12$, $-0.5$)
    & $-3.11^{+0.92}_{-1.11}$ \\
Log VMR of Mg
    & $\log_{10}\mathrm{VMR}_\mathrm{Mg}$
    & $\mathcal{U}$($-12$, $-0.5$)
    & $-4.21^{+1.23}_{-1.46}$ \\
Log VMR of Si
    & $\log_{10}\mathrm{VMR}_\mathrm{Si}$
    & $\mathcal{U}$($-12$, $-0.5$)
    & $-3.05^{+0.98}_{-1.15}$ \\
Equilibrium Temperature
    & $T_\mathrm{eq}$ (K)
    & $\mathcal{U}$(1500, 5500)
    & $3735.06^{+612.29}_{-499.83}$ \\
Log Infrared Opacity
    & $\log_{10}\kappa_\mathrm{IR}$ (cm${}^2$ g${}^{-1}$)
    & $\mathcal{U}$($-4$, 0.5)
    & $-0.60^{+0.57}_{-0.89}$ \\
Log Optical-to-Infrared Opacity
    & $\log_{10}\gamma$
    & $\mathcal{U}$($-1$, 1.5)
    & $0.43^{+0.15}_{-0.11}$ \\
Keplerian Velocity
    & $K_p$ (km s${}^{-1}$)
    & $\mathcal{U}$(150, 250)
    & $196.67^{+2.71}_{-2.59}$ \\
Radial Velocity Offset
    & RV (km s${}^{-1}$)
    & $\mathcal{U}$($-40$, 40)
    & $3.91^{+1.65}_{-1.69}$ \\
\hline
\textbf{Chemical Equilibrium Retrieval} & & & \\
\hline
Carbon Abundance
    & [C/H]
    & $\mathcal{U}$($-3$, 4)
    & $1.35^{+0.47}_{-0.48}$ \\
Oxygen Abundance
    & [O/H]
    & $\mathcal{U}$($-3$, 3)
    & $1.78^{+0.54}_{-0.75}$ \\
Iron Abundance
    & [Fe/H]
    & $\mathcal{U}$($-3$, 3)
    & $1.19^{+0.42}_{-0.49}$ \\
Magnesium Abundance
    & [Mg/H]
    & $\mathcal{U}$($-7$, 3)
    & $0.20^{+0.72}_{-0.96}$ \\
Silicon Abundance
    & [Si/H]
    & $\mathcal{U}$($-3$, 3)
    & $0.93^{+0.58}_{-0.55}$ \\
Equilibrium Temperature
    & $T_\mathrm{eq}$ (K)
    & $\mathcal{U}$(1500, 5500)
    & $3979.53^{+380.40}_{-364.51}$ \\
Log Infrared Opacity
    & $\log_{10}\kappa_\mathrm{IR}$ (cm${}^2$ g${}^{-1}$)
    & $\mathcal{U}$($-4$, 0)
    & $-0.90^{+0.32}_{-0.38}$ \\
Log Optical-to-Infrared Opacity
    & $\log_{10}\gamma$
    & $\mathcal{U}$($-1$, 1.5)
    & $0.46^{+0.08}_{-0.07}$ \\
Keplerian Velocity
    & $K_p$ (km s${}^{-1}$)
    & $\mathcal{U}$(150, 250)
    & $197.26^{+2.37}_{-2.34}$ \\
Radial Velocity Offset
    & RV (km s${}^{-1}$)
    & $\mathcal{U}$($-40$, 40)
    & $3.50^{+1.46}_{-1.47}$ \\
\enddata
\tablenotetext{}{Note that retrieved elemental abundances are relative to solar values, as discussed in Section \ref{subsec:retrieval-results}.}
\end{deluxetable*}

In the case of the free-chemistry retrieval, we find that both $K_p$ and RV are well constrained, with $K_p = 196.67^{+2.71}_{-2.59}$ km s${}^{-1}$ and RV = $3.91^{+1.65}_{-1.69}$ km s${}^{-1}$, largely in line with our cross-correlation analysis. While many species had peak correlations at negative RVs (see Table \ref{tab:detections}), the correlation features themselves are broad due to the limited orbital phase coverage of our observations, and are mostly within the uncertainties of our retrieved value. The $K_p$ values of our CCF analysis are also for the most part within the uncertainties of the $K_p$ of our free-chemistry retrieval. As expected, the data prefer a strong thermal inversion, as seen in the top-right plot in Figure \ref{fig:freecorner}. The volume mixing ratios (VMRs) for CO, Fe, Mg, and Si are well constrained in the free-chemistry retrieval.

In the case of our chemical equilibrium retrieval, we again find that both $K_p$ and RV are well constrained, with $K_p = 197.26^{+2.37}_{-2.34}$ km s${}^{-1}$ and RV = $3.50^{+1.46}_{-1.47}$ km~s${}^{-1}$. These results largely agree with both the values from the free-chemistry retrieval as well as most values from our CCF analysis. The chemical equilibrium retrieval again points towards a strong thermal inversion. The retrieved profiles in both cases are broadly consistent with the dayside brightness temperature of $T_{\rm{b,day}} = 3237 \pm 59$~K inferred from secondary eclipse measurements by \cite{Cabot2021}, though we note that this is a bandpass-dependent brightness temperature rather than a direct constraint on the T-p profile. 

In general, the chemical equilibrium retrieval favours a metal-enriched atmosphere relative to solar values, with supersolar C, O, Fe, and Si abundances. We note, however, that this apparent enrichment is not uniform, as oxygen is more highly enhanced relative to the other species. The corresponding posterior medians for C/O, Fe/O, and Si/O are therefore subsolar, which we discuss in additional detail in Section \ref{subsec:abundances}. 

\begin{figure}
    \centering
    \includegraphics[]{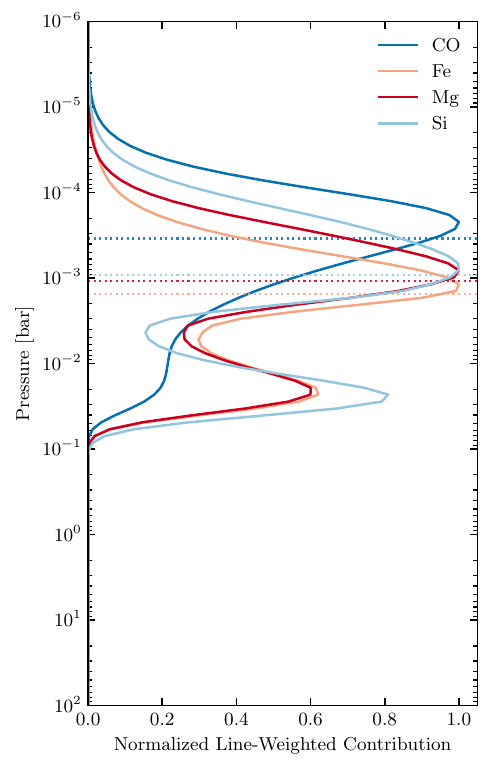}
    \caption{Line-weighted contribution functions for CO, Fe, Mg, and Si at the SPIRou wavelength range calculated with \texttt{petitRADTRANS}. The dashed horizontal lines indicate the median pressure probed for each species.}
    \label{fig:contribution}
\end{figure}

Figure \ref{fig:free_vs_chemeq} compares the T-p profiles and VMRs for CO, Fe, Mg, and Si from the free chemistry and chemical equilibrium retrievals. In the case of the latter, we calculated VMRs as a function of pressure from the retrieved elemental abundances using \texttt{FastChem}; in the case of the former, retrieved VMRs were assumed to be constant with pressure. We also calculated contribution functions for each species using \texttt{petitRADTRANS} (Figure \ref{fig:contribution}) and over-plotted averaged values on the VMR plots. As can be seen in the figure, the T-p profiles are consistent between the two retrievals, and the VMRs are generally consistent at the pressures probed by our observations. The VMRs tended to diverge at lower pressures, and in the case of Si, also diverge at pressures deep in the atmosphere. This illustrates a limitation in the free-chemistry retrieval: despite allowing flexibility on abundances at the effective line-forming region, it is less well-suited to capturing pressure-dependent abundance variations. The retrieved VMRs should therefore be interpreted as abundances specifically at the line-forming region probed by our observations.

\begin{figure*}
    \centering
    \includegraphics[]{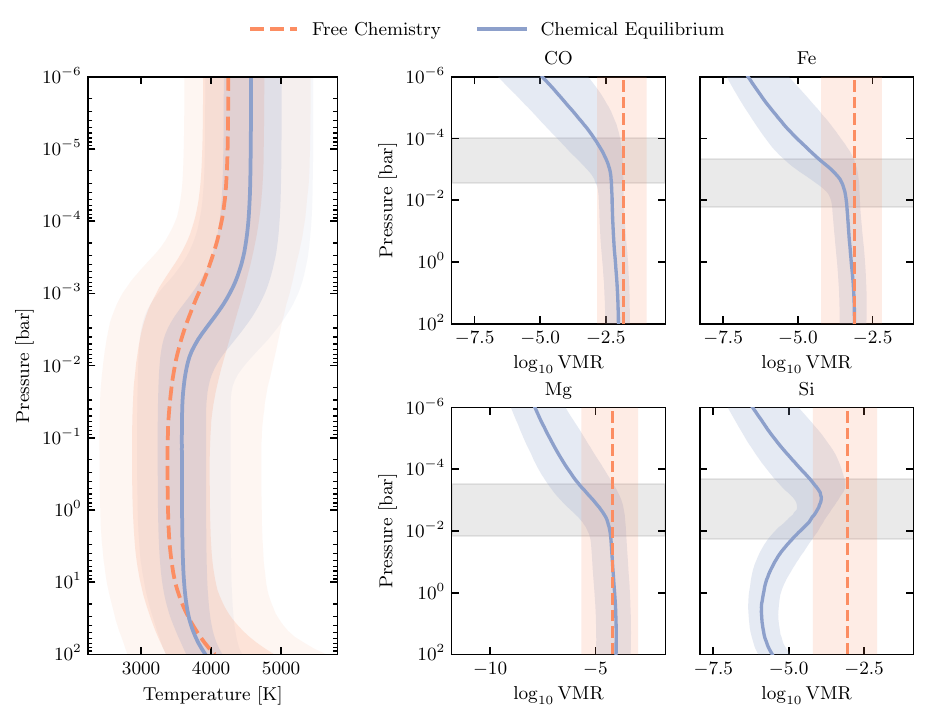}
    \caption{A comparison of the temperature-pressure profiles (left) and volume mixing ratios (right 4 panels) from the free chemistry retrieval (plotted as dashed orange lines) and chemical equilibrium retrieval (plotted as solid blue lines). Confidence intervals are indicated by the shaded regions; for the T-p profiles we show 68\% and 95\% confidence intervals, while the volume mixing ratio panels only show 68\% confidence intervals for visual simplicity. In the volume mixing ratio panels, the shaded horizontal grey regions indicate the central 68\% of averaged line-weighted contribution functions calculated with \texttt{petitRADTRANS} for our SPIRou observations for each species. The contribution functions are also plotted in Figure \ref{fig:contribution}.}
    \label{fig:free_vs_chemeq}
\end{figure*}

We note as well that these values are relative to solar, rather than relative to the host star. [Fe/H]${}_*$ has been measured to be $-0.1 \pm 0.12$ from spectroscopic modeling \citep{Cabot2021}, which would suggest that the planet is enriched in iron relative to its host. However, the authors caution that the rapid rotation of the host star ($v\sin i = 85 \pm 6$ km~s${}^{-1}$; \citealt{Cabot2021}) leads to widening and broadening of spectral lines which makes the uncertainties on [Fe/H]${}_*$ large, and the star may well be more metal-rich than this value suggests (as would be expected for a hot Jupiter host; \citealt{Fischer2005}). Additionally, there are no published stellar abundances for carbon, oxygen, magnesium, or silicon at the time of writing. We are therefore unable to compare our retrieved abundances to those of the host star, and default to solar abundances throughout our discussion.

\section{Discussion}
\label{sec:discussion}

\subsection{Comparison with Previous Work}
\label{subsec:comparison}
{Our observations yield evidence for both refractory (Fe, Mg, Si) and volatile (CO) species in the dayside atmosphere of TOI-1518b. These detections complement previous studies in both the optical and near-infrared,} as discussed in Section \ref{sec:intro}. In particular, we find evidence for CO emission in the dayside atmosphere of TOI-1518b, agreeing with the \textit{K}-band detection of \cite{Finnerty2026}. Our detection of Fe emission in the near-infrared is consistent with the optical detection by \cite{Petz2025}, as well as optical transmission detections by \cite{Simonnin2025} and \cite{Basinger2025}. We also find evidence for Mg and Si, in line with detections from \cite{Petz2025} and \cite{Simonnin2025}.

{We can compare our retrieved abundances for Fe and Mg quantitatively with those of \cite{Simonnin2025}, noting that while \cite{Simonnin2025} did detect Si through cross-correlation, they were unable to include it in their retrievals due to a lack of a suitable line list. Our free-chemistry retrieval yields $\log_{10}\mathrm{VMR}_{\mathrm{Fe}}=-3.11^{+0.92}_{-1.11}$ and $\log_{10}\mathrm{VMR}_{\mathrm{Mg}}=-4.21^{+1.23}_{-1.46}$. In comparison, the retrieval analysis of the planet's optical transmission spectrum in \cite{Simonnin2025} found values of $-4.88^{+0.63}_{-0.76}$ and $-5.91^{+1.06}_{-1.89}$, respectively. Our posterior medians therefore point to higher neutral Fe and Mg abundances than those of \cite{Simonnin2025}, though we note that the uncertainties are broad and the differences are modest (1.4$\sigma$ and 0.9$\sigma$ respectively for Fe and Mg). We also note that these differences should be interpreted cautiously, as our NIR observations probe the dayside atmosphere, whereas their optical observations probe the terminator region. Furthermore, our retrieval analyses make different assumptions about the planet's thermal structure. \cite{Simonnin2025} also cautioned that their retrieved abundances for species other than Fe may be biased by species-dependent velocity offsets. We therefore do not interpret the differences in our retrieved abundances as evidence for compositional variation between the dayside and the terminator region. Future work analyzing both datasets under the same retrieval framework may be able to shed additional light on these differences, if they are indeed shown to be significant.}

\cite{Petz2025} additionally report evidence for Fe${}^+$, Ni, and Cr in the dayside atmosphere. We did not search for Fe${}^+$ due to a lack of emission lines in the near-infrared, nor did we search for Ni due to the fact that \texttt{petitRADTRANS} does not currently have a high-resolution Ni line list available. We did search for Cr but were unable to detect it; this is also likely due to a lack of strong lines in the near-infrared.

{Both our free-chemistry and chemical equilibrium retrievals favour strong thermal inversions, with broadly consistent profiles between the two approaches (see Figure \ref{fig:free_vs_chemeq}). Our retrieved profiles} tend to prefer hotter temperatures than those of \cite{Finnerty2026}, though the posteriors are wide in both cases and thus are not discrepant. A combined analysis of both the SPIRou/CFHT data presented here and the KPIC/Keck data of \cite{Finnerty2026}---as well as perhaps the optical dayside data from \cite{Petz2025}---may provide stronger, more unified constraints on the planet's thermal structure. 

\subsection{Atmospheric Dynamics}
\label{subsec:dynamics}
Both our retrieval analyses favor redshifted RV offsets, with median offsets of $3.91^{+1.65}_{-1.69}$ km s${}^{-1}$ and $3.50^{+1.46}_{-1.47}$ km s${}^{-1}$ for the free-chemistry and chemical-equilibrium retrievals, respectively (corresponding to approximate deviations from zero of $\sim2.3\sigma$ and $\sim2.4\sigma$, respectively). Such a redshift could be indicative of atmospheric dynamics and/or day-night winds, although the statistical significance of the offsets is modest. Our CCF detections, on the other hand, generally preferred blueshifted RVs, though larger uncertainties in most cases prevented us from robustly determining the sign of any potential offset.

As seen in Figure \ref{fig:ccf-results} and Table \ref{tab:detections}, we also find that the the best-fit $K_p$ values vary between species and nights, although the uncertainties are large enough that most of these differences are not statistically significant. In particular, our Mg CCF favours a higher apparent $K_p$ than the other refractory species (Fe and Si), though again, we emphasize that the uncertainties are large. Interestingly, a qualitatively similar species-dependent ordering was detected in transmission by \cite{Simonnin2025}, who found Mg to prefer an apparent $K_p$ $\sim$15--23 km s${}^{-1}$ higher than that of Fe or Si (though note that these observations probe a different atmospheric region).

In general, the best-fit values for the species detected in our analysis aside from Mg tend to peak at lower $K_p$ values than the expected value of $K_p \sim 207$ km s${}^{-1}$, although most of these offsets are modest given the large uncertainties. The combined Fe and CO measurements fall $\sim1.7\sigma$ and $1.5\sigma$ below the expected value, respectively, while the individual-night measurements are generally within $\lesssim 2\sigma$, with the exception of the N3 Fe measurement, which falls $\sim2.7\sigma$ below the expected value. 
Recent theoretical work from \cite{Wardenier2025} has demonstrated how planetary rotation and atmospheric winds can produce lower-than-expected values for $K_p$ in emission spectra. However, our measurements are not precise enough to distinguish between these effects and/or attribute our $K_p$ measurements to dynamics. 
Additional, higher-SNR data (particularly post-eclipse) would be useful in better constraining these velocity offsets, and using them to interpret overall dynamics and/or species-dependent dynamics in the planet's atmosphere.

\subsection{Abundance Ratios and Possible Formation Pathways}
\label{subsec:abundances}

From the results of the chemical equilibrium retrieval presented in Section \ref{subsec:retrieval-results}, we are able to derive abundance ratios for the detected species. We calculated these sample-by-sample from the full joint posterior, ensuring that the correlations between our retrieved elemental abundances were preserved.

We find a carbon-to-oxygen ratio of [C/O] = $-0.35^{+0.34}_{-0.40}$ dex. The posterior median weakly favours a mildly subsolar C/O, though the broad credible interval also encompasses solar and supersolar values. 
For comparison, \cite{Finnerty2026} also found broad constraints of [C/O] from their \textit{K}-band observations, with their free chemistry retrieval favouring a supersolar posterior median and their chemical equilibrium retrieval favouring values closer to solar. Note, however, that comparisons are difficult as the credible intervals are broad in both studies.

{We also calculated individual volatile-to-refractory ratios for Fe, Mg, and Si, obtaining values of [O/Fe] = $0.54^{+0.36}_{-0.39}$, [O/Mg] = $1.49^{+0.90}_{-0.65}$, and [O/Si] = $0.76^{+0.49}_{-0.53}$ dex, alongside [C/Fe] = $0.17^{+0.21}_{-0.22}$, [C/Mg] = $1.11^{+0.93}_{-0.54}$, and [C/Si] = $0.39^{+0.36}_{-0.35}$ dex. We computed these ratios sample-by-sample from the full joint posterior. The results generally point to volatile enrichment relative to the measured refractories, although we note that the [C/Fe] remains consistent with solar at the 68\% level, and the Mg-based ratios have large uncertainties due to the relatively weak constraints on Mg from our retrieval.}

We then compared our measured {refractory and volatile abundances} to the formation framework proposed by \cite{Chachan2023}. In this framework, Si/H traces the solid-to-gas accretion ratio of a planet (as refractories such as Si should be present in solid phase throughout most of the protoplanetary disk) while O/Si and C/Si should vary with distance and time. {While \cite{Chachan2023} use Si as a representative refractory in their paper, the assumption is that refractories scale together.} This framework builds on earlier work \citep[e.g.,][]{Oberg2011} which proposed that the composition of a gas giant's atmosphere should provide evidence as to where in the disk it formed. We note that this picture is simplified in several ways; most notably, it assumes that planets accrete their cores and atmospheres at a single location in the disk, and it does not take into account the effects of planetesimals, which can also lock up solids and later be accreted into the planetary envelope during migration. Planetesimal accretion has a significant impact on planetary compositions, as demonstrated in e.g., \cite{Danti2023} and \cite{Balogh2026}. Nevertheless, comparing the abundances of refractory elements, C, and O to various models in the \cite{Chachan2023} framework can offer valuable insights into a planet's possible formation environment and accretion history.

{As noted above, the formation framework of \cite{Chachan2023} assumes that the major refractory elements Fe, Mg, and Si scale together, while Si is used as a representative tracer of the refractory inventory. Given that our retrieval constrained all three of these elements, however, we instead defined a combined refractory abundance $\mathrm{R} \equiv \mathrm{Fe} +\mathrm{Mg} + \mathrm{Si}$, following the approach of several other studies which have used combined refractory tracers \citep[e.g.,][]{Smith2024,Sanchez2026,Kanumalla2026} and summing the elemental number abundances of the individual elements. In our case, we calculated the refractory enrichment relative to solar as:}

\begin{equation}
    [\mathrm{R}/\mathrm{H}] = \log_{10} \left[ \frac{
    \sum_{X=(Fe,Mg,Si)}(X/\mathrm{H})_\odot 10^{[X/\mathrm{H}]}
    }{
    \sum_{X=(Fe,Mg,Si)} (X/\mathrm{H})_\odot
    }
    \right],
\end{equation}

{where $(X/\mathrm{H})_\odot$ refers to the solar elemental abundances adopted from \cite{Asplund2009}. We calculated [R/H], O/R, and C/R sample-by-sample from our full joint posterior, preserving the correlations between the retrieved abundances. We also transformed the formation tracks of \cite{Chachan2023} into this combined refractory framework, assuming the uniform refractory scaling adopted in their models.}

\begin{figure*}
    \centering
    \includegraphics[width=\linewidth]{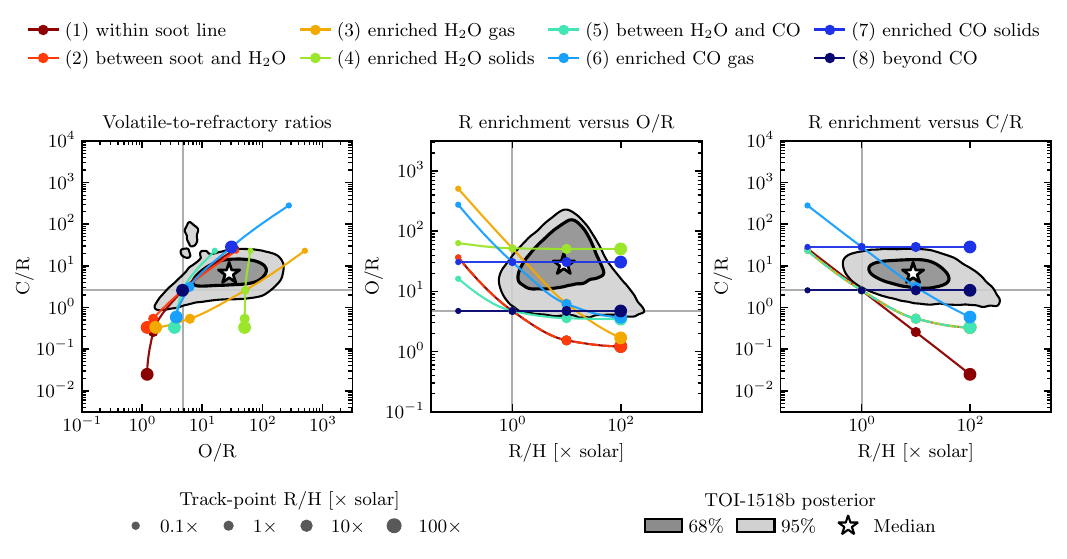}
    \caption{Our retrieved/derived values of {R/H, O/R, and C/R, where R refers to the combined refractory abundance (i.e., Fe+Mg+Si),} plotted against the formation tracks of \cite{Chachan2023}. {The tracks have been transformed from the original Si-based framework under the assumption that the major refractory elements scale together.} The tracks are as described in the top legend; note that tracks 1 and 2 overlap in the middle panel, and tracks 2, 3, 4, and 5 overlap in the final panel. As indicated by the bottom legend, the point size corresponds to the {refractory} enrichment relative to solar, and the grey shaded regions correspond to the 68\% and 95\% credible regions from our chemical equilibrium retrieval, with the median posterior indicated by a star. Note that the lines corresponding to each track have been interpolated between the individual points. The best matching track passes through the 68\% credible region in all 3 panels.}
    \label{fig:chachan}
\end{figure*}

{From our chemical equilibrium retrieval, we find [R/H] = $0.95^{+0.45}_{-0.50}$ dex, corresponding to a combined refractory enrichment of approximately 8.9 times solar. We also derived O/R = 28.05 and C/R = 6.61, corresponding to [O/R] = $0.77^{+0.38}_{-0.43}$ and [C/R] = $0.41^{+0.21}_{-0.24}$ dex.} Figure \ref{fig:chachan} compares these results to the formation tracks of \cite{Chachan2023}, using values from their Table 2. We computed the 3D joint posterior density for the three ratios {([R/H], O/R, C/R)} and evaluated it along the 8 formation tracks, determining the point at which each track passed through the highest density region of the posterior. We found that the enriched CO gas scenario (i.e., track 6 in the \citealt{Chachan2023} framework) intersects the 68\% highest density region, whereas the beyond-CO scenario (track 8), along with tracks 1, 2, and 5, intersect the posterior at the $\sim$95\% level, and the remaining tracks intersect the posterior only beyond 95\%. {The enriched CO gas scenario therefore provides the strongest agreement with our data under the assumptions of our models, though the data remain broadly consistent with several other pathways.} 

Our retrieved [C/O] of $-0.35^{+0.34}_{-0.40}$ dex could also be compatible with possible accretion of additional oxygen-rich material during migration through the protoplanetary disk. This scenario is broadly consistent with the modeling framework of \cite{Balogh2026}, who found that O/H and C/H abundances at this level would require formation near the CO line; though a Si/H abundance at the level we retrieve in our analysis would require additional planetesimal accretion during migration (which in turn may drive down O/H and C/H). More complex modeling techniques focused on factors which can increase the CO content of accreted solids could help shed light on the formation pathways that could result in these CO-related tracks in the \cite{Chachan2023} framework. 

{As a robustness test, we repeated our analysis with Si and Fe individually as the anchoring refractory species, recomputing the abundance ratios with Fe or Si in place of R sample-by-sample from the full joint posterior.} Here we again found that the data broadly match the enriched CO gas scenario (track 6) as well as in both cases the beyond-the-CO-line scenario (track 8), {demonstrating that the compatibility with CO-related formation scenarios is not limited to the combined-refractory definition.} Overall, the data therefore occupy a region consistent with CO-related formation, but do not necessarily distinguish a unique formation/accretion pathway in the \cite{Chachan2023} framework. {We also note that the exact compatibility of each track varies when different refractory tracers are used, highlighting potential uncertainties associated with linking measured atmospheric abundances to formation scenarios.}

If the data are indeed consistent with formation near the CO snow line, TOI-1518b would deviate from the tendency for misaligned UHJs to be enhanced in refractories relative to volatiles proposed by \cite{Kanumalla2026}. Our results are instead closer to those of \cite{Pelletier2025}, who found the UHJ WASP-121b to be enhanced in volatiles relative to refractories and thus consistent with a more ice-rich formation scenario (though a follow-up analysis using observations from JWST found that the data may also be consistent with rock-rich formation scenarios; \citealt{Pelletier2026b}). 

We stress again, however, that our posteriors are broad, and that our results rely on several assumptions. {In particular, it is important to note that our retrieved elemental abundances depend on the assumed gas-phase chemical equilibrium model, and do not necessarily represent the planet's bulk composition. As mentioned earlier, \texttt{FastChem} accounts for elemental partitioning between neutral atoms, ions, and molecules, and this can vary considerably with temperature and pressure. For example, equilibrium calculations using our retrieved abundances showed that Si can be predominantly bound in SiO at relatively high pressures, while Fe, Mg, and Si can all become substantially ionized at higher temperatures/lower pressures. Recent observational work has also shown how gaseous SiO can be a valuable tracer of the refractory silicon inventory as well as atmospheric condensation processes \citep{Parker2026}. What's more, the chemical equilibrium calculations predict that a large fraction of oxygen may be found in atomic O rather than CO, H${}_2$O, or OH; and as atomic O is not directly constrained by our observations, our inferred O/H and volatile-to-refractory ratios therefore depend on the adopted equilibrium chemistry and temperature-pressure structure.}

{Furthermore, although our retrieval does account for gas-phase partitioning, it does not include the effects of processes such as condensation, rainout, or nightside cold-trapping. These processes could act to deplete refractory elements from the observable gas phase in our observations, potentially altering the relative abundances of Fe, Mg, and Si and our inferred refractory-to-volatile abundance ratios. As a result, our inferred atmospheric refractory inventory could differ from the planet's bulk refractory composition. Together with the broad posteriors from our retrievals, the simplified assumptions of the formation framework, and the lack of measured stellar abundances, these limitations mean that our comparisons with \cite{Chachan2023} should be understood to be indicative of potential formation scenarios, rather than a unique determination of where the planet formed and/or its accretion history.}

In the future, additional observations (including perhaps with IGRINS-2, to offer a more direct comparison with \citealt{Kanumalla2026})---and, importantly, measurements of the host star's abundances---would be informative in better constraining the planet's formation history.

\section{Conclusions}
\label{sec:conclusions}

In this work, we presented high-resolution, near-infrared spectroscopy of the ultra-hot Jupiter TOI-1518b obtained with SPIRou/CFHT. Through a cross-correlation analysis with two observing epochs targeting the planet's pre-eclipse dayside atmosphere, we found evidence for emission due to Fe, Mg, Si, and CO, though we note that only Fe and CO yielded candidate signals on both nights. We further characterized the planet's atmosphere through a retrieval analysis, finding {evidence for enriched elemental abundances relative to solar. A comparison of our retrieved refractory and volatile abundances suggests that our observations are} possibly consistent with a CO-enriched formation scenario, though additional observations will be needed to better match the data to specific formation pathways. 

Based on our results, TOI-1518b is an excellent candidate for future high-resolution observations in the near-infrared targeting refractory and volatile species. While our modest observing program on a 3--4m-class telescope (which was heavily affected by poor weather) was able to provide evidence for a number of atmospheric species, additional observations with, for e.g., IGRINS-2 at the Gemini North Observatory \citep[e.g.,][]{Choi2025,Kanumalla2026} would likely be able to better constrain the planet's atmospheric makeup, shedding further light on its composition, dynamics, and possible formation/evolutionary history. Nevertheless, our results demonstrate the continued power of 3--4m-class telescopes in characterizing exoplanet atmospheres even as we move into the era of extremely large telescopes (ELTs). Highly specialized instrumentation such as SPIRou on smaller telescopes like CFHT can offer powerful reconnaissance observations and yield constraints on hot exoplanet atmospheres, allowing us to prioritize the most promising targets for larger facilities.

\begin{acknowledgments}

We thank Luc Arnold (Resident Astronomer, queue coordinator on duty), Nadine Manset (Resident Astronomer, Director of Science Operations), Helen Januszewski (queue observer on duty), Benoit Epinat (queue coordinator on duty), Alexis Acohido (queue observer on duty), Heather Flewelling (queue coordinator on duty), and the rest of the staff at the Canada-France-Hawaiʻi Telescope for their work in obtaining these observations and maintaining the operations of the telescope.

{We thank the anonymous referee for their constructive and insightful feedback, which helped us to emphasize the findings of this work and ensure the robustness of our analysis.}

Based on observations obtained at the Canada-France-Hawaiʻi Telescope (CFHT) which is operated by the National Research Council of Canada, the Institut National des Sciences de l'Univers of the Centre National de la Recherche Scientifique of France, and the University of Hawaiʻi. CFHT is located on Maunakea on Hawaiʻi Island, a mountain of considerable cultural, natural, and ecological significance. Maunakea is a sacred site to Native Hawaiians, also known as Kānaka ʻŌiwi. We would like to thank the Canada-France-Hawaiʻi Telescope (CFHT) Operations and Software Groups for their contributions and diligence in maintaining observatory operations; the CFHT Astronomy Group for their observation coordination and data acquisition efforts; and the CFHT Finance \& Administration Group for their contributions to the management and administration of the observatory. Based on observations obtained with SPIRou, an international project led by Institut de Recherche en Astrophysique et Planetologie, Toulouse, France.

E.K.D.\ acknowledges the support of a Banting Postdoctoral Fellowship -- NSERC. 

E.dM.\ would like to acknowledge support from the UK
Science and Technology Facilities Council (STFC; grant No.
ST/X00094X/1).

{J.D.T. was supported by NASA through Grant/Contract No. G06165 issued through the TESS General Investigator Program.}

This research made use of the open-source \texttt{STARSHIPS} code, a project developed and maintained largely through the efforts of graduate students and early-career researchers. We thank Anne Boucher, Antoine Darveau-Bernier, Romain Allart, Mathis Bouffard, Frédéric Genest, Jennifer Glover, Georgia Mraz, Zoe Shu, and others for their ongoing work in maintaining this valuable resource for the community.

This research used the facilities of the Canadian Astronomy Data Centre operated by the National Research Council of Canada with the support of the Canadian Space Agency.

This research has made use of the NASA Exoplanet Archive \citep{exoplanet_archive}, which is operated by the California Institute of Technology, under contract with the National Aeronautics and Space Administration under the Exoplanet Exploration Program.

This research has made use of data obtained from or tools provided by the portal exoplanet.eu of The Extrasolar Planets Encyclopaedia. We thank the Exoplanet Team for their ongoing work to provide this invaluable resource to the community.

We acknowledge the use of the ExoAtmospheres database during the preparation of this work. We thank the Exoplanets and Astrobiology Group at the Instituto de Astrofísica de Canarias for their ongoing work to provide this invaluable resource to the community. 

This research was enabled in part by support provided by Compute Ontario (computeontario.ca) and the Digital Research Alliance of Canada (alliancecan.ca).

We acknowledge the use of AI-assisted tools in debugging code used in this analysis. All scientific interpretations, results, and conclusions are the responsibility of the authors.

\end{acknowledgments}

\facilities{CFHT(SPIRou), CADC, Exoplanet Archive, Extrasolar Planets Encyclopaedia, ExoAtmospheres Database}

\software{
    \texttt{APERO} \citep{Cook2022},
    \texttt{astropy}, \citep{astropy:2013,astropy:2018,astropy:2022},
    \texttt{emcee} \citep{emcee},
    \texttt{FastChem} \citep{Stock18},
    \texttt{matplotlib} \citep{matplotlib},
    \texttt{NumPy} \citep{numpy},
    \texttt{petitRADTRANS} \citep{petitradtrans},
    \texttt{SciPy} \citep{scipy},
    \texttt{STARSHIPS} \citep{Boucher2023},
    \texttt{TAPAS} \citep{tapas},
          }

\appendix

\section{Effects of Different Reduction Parameters on Our Analysis}
\label{app:grid}

\begin{figure}
    \centering
    \includegraphics[]{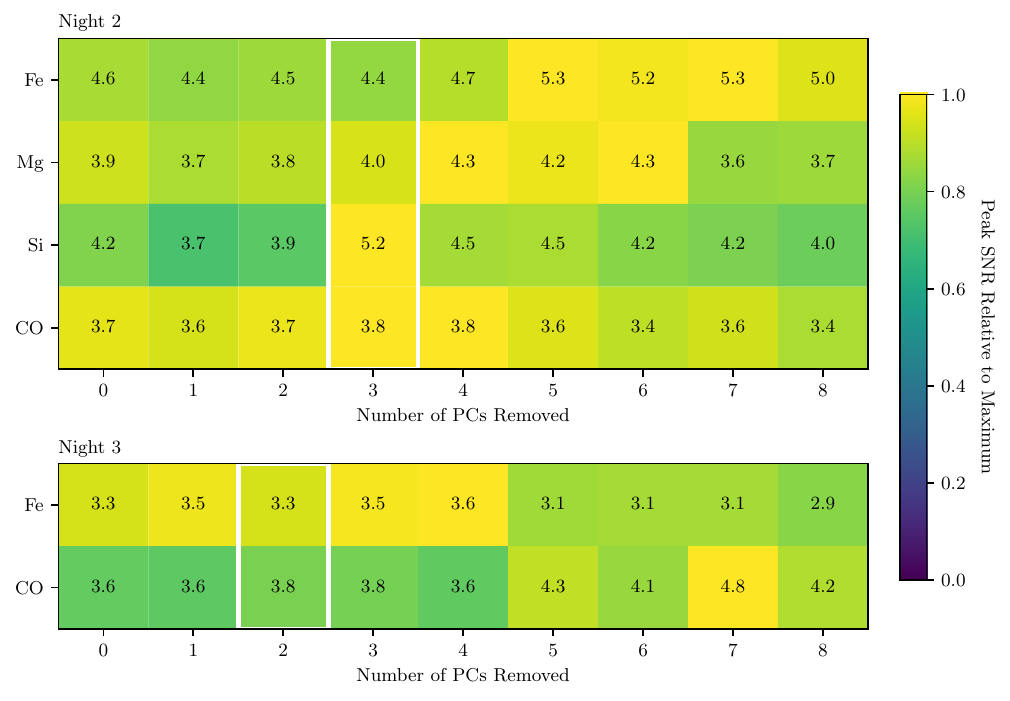}
    \caption{Peak SNR of the candidate signal for each species as a function of the number of PCs removed. The top plot shows the results for the four candidate signals on N2, while the bottom shows the results for the 2 candidate signals on N3. Each row represents one species, and the number in each box corresponds to the peak SNR for that species at a given number of PCs removed. The boxes are color-coded relative to the maximum peak SNR across all PCs, and the adopted number of PCs on each night (i.e., 3 PCs removed on N2 and 2 PCs removed on N3) is outlined in white.}
    \label{fig:grid}
\end{figure}

Figure \ref{fig:grid} presents the results of carrying out our cross-correlation analysis on each candidate signal for a grid of PCs ranging from 0 to 8.The signals are present at SNR $>3$ in nearly every case; the exception is when 8 PCs are removed from N3, at which point the Fe signal decreases in strength to SNR = 2.9. In general the signals also do not vary by SNR $>1$, with the exceptions being Si on N2 (which ranges from SNR = 3.9 at minimum to 5.2 at maximum) and CO on N3 (which ranges from SNR = 3.6 at minimum to 4.8 at maximum). The maximum Si signal on N2 coincides with our chosen number of PCs for that night, while the maximum CO signal on N3 coincides with 7 PCs removed, as compared to the 2 that we adopted for that night.

As discussed in Section \ref{sec:reduc}, we chose to remove the lowest number of PCs suggested by the $\Delta$CCF analysis on each night rather than apply a different set of reduction parameters to each species. The peak SNR for the number of PCs chosen therefore doesn't necessarily correspond with the overall peak SNR for a given species; in fact, the only cases for which the peak SNR corresponds with the number of PCs chosen are Si and CO on N2.

\section{Contamination from OH Airglow}
\label{app:oh}
\begin{figure}
    \centering
    \includegraphics[width=\linewidth]{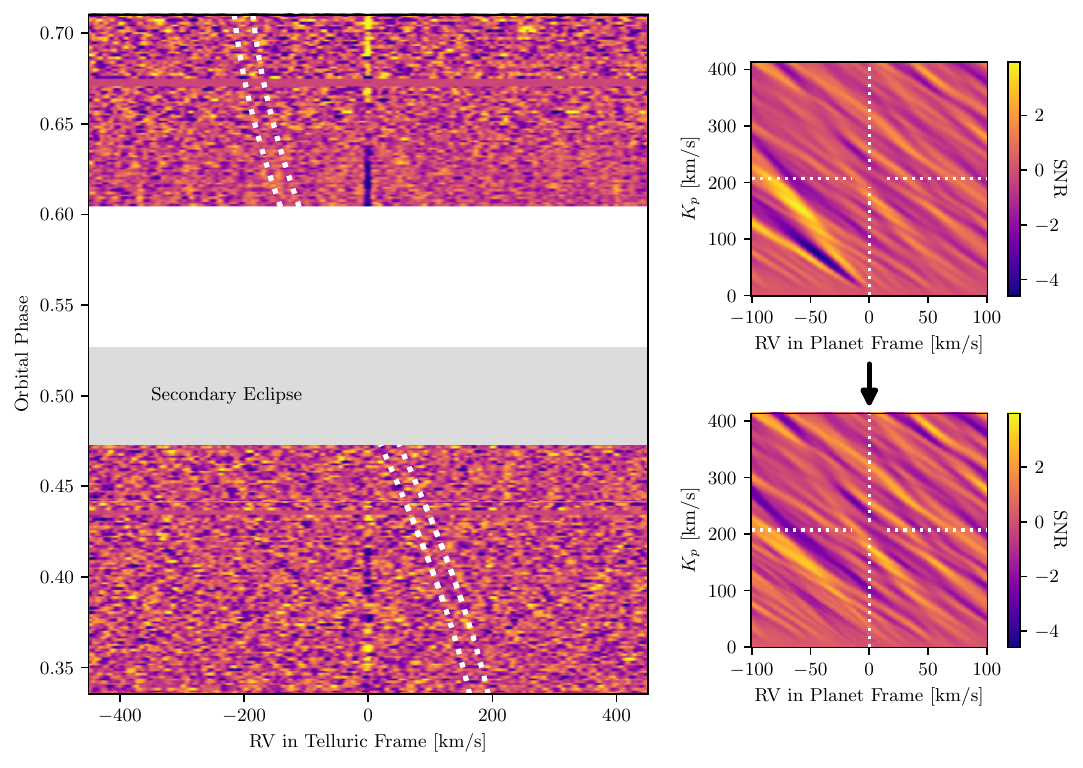}
    \caption{Contamination from OH airglow in our OH CCFs, before and after masking the OH airglow feature. \textbf{Left:} The results of cross-correlating our three nights of data with an OH model prior to shifting to the planetary rest frame. The expected orbital velocity trail of the planet is marked by the dashed white lines, and the location of secondary eclipse is marked by a shaded grey region. The persistent OH airglow contamination is visible as a vertical feature; the magnitude of the feature changes over time, but is present in all 3 nights of observation. \textbf{Right:} The $K_p$-RV maps created from cross-correlating our N2 observations with our OH model before (top) and after (bottom) masking the OH airglow feature. Before masking, the feature is present as a strong correlation signal at negative RVs, as the data have been shifted from the telluric frame into the planetary rest frame. OH is not detected even after masking the feature.}
    \label{fig:oh}
\end{figure}

As noted in Section \ref{subsec:oh}, a persistent contaminant was present at the Earth's velocity in our OH CCFs. This feature can be seen in the left panel of Figure \ref{fig:oh}; the planet's expected orbital velocity is over-plotted to demonstrate that the OH feature does not cross the planetary trail. In order to search for OH in our cross-correlation analysis, we masked CCF values $\pm$12 km s${}^{-1}$ of the feature. OH is not detected in our CCF analysis even when the contaminating feature is masked, as seen in the bottom-right subplot in Figure \ref{fig:oh}.

\section{Example Model Spectra}
\label{app:models}
\begin{figure*}
    \centering
    \includegraphics[width=\linewidth]{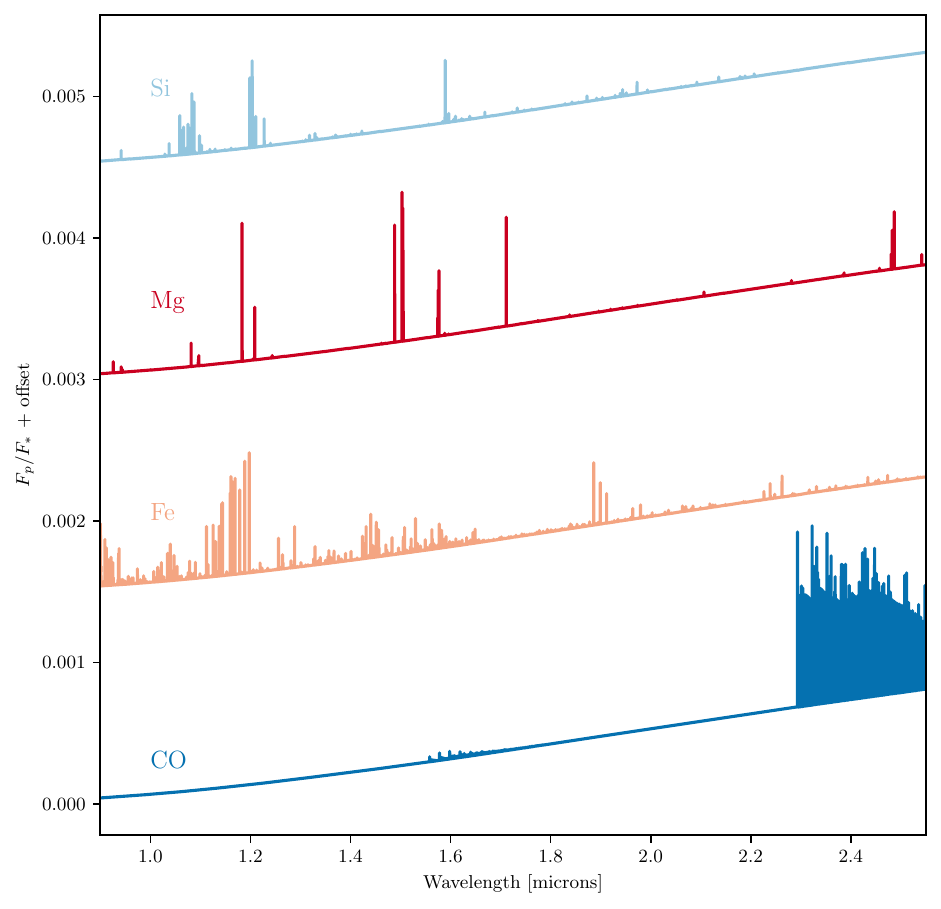}
    \caption{Model spectra generated for (from bottom to top) CO, Fe, Mg, and Si, following the methods described in Section \ref{subsec:models}. Note that Fe, Mg, and Si are plotted with an offset for visual clarity.}
    \label{fig:models}
\end{figure*}

Figure \ref{fig:models} displays the model spectra generated for CO, Fe, Mg, and Si, using the methods described in Section \ref{subsec:models}. Note that the instrumental and rotational broadening kernels have already been applied to these models. 

\section{Retrieval-Informed Cross-Correlation Results}
\label{app:retrieval-ccf}

\begin{figure*}
    \centering
    \includegraphics[width=\linewidth]{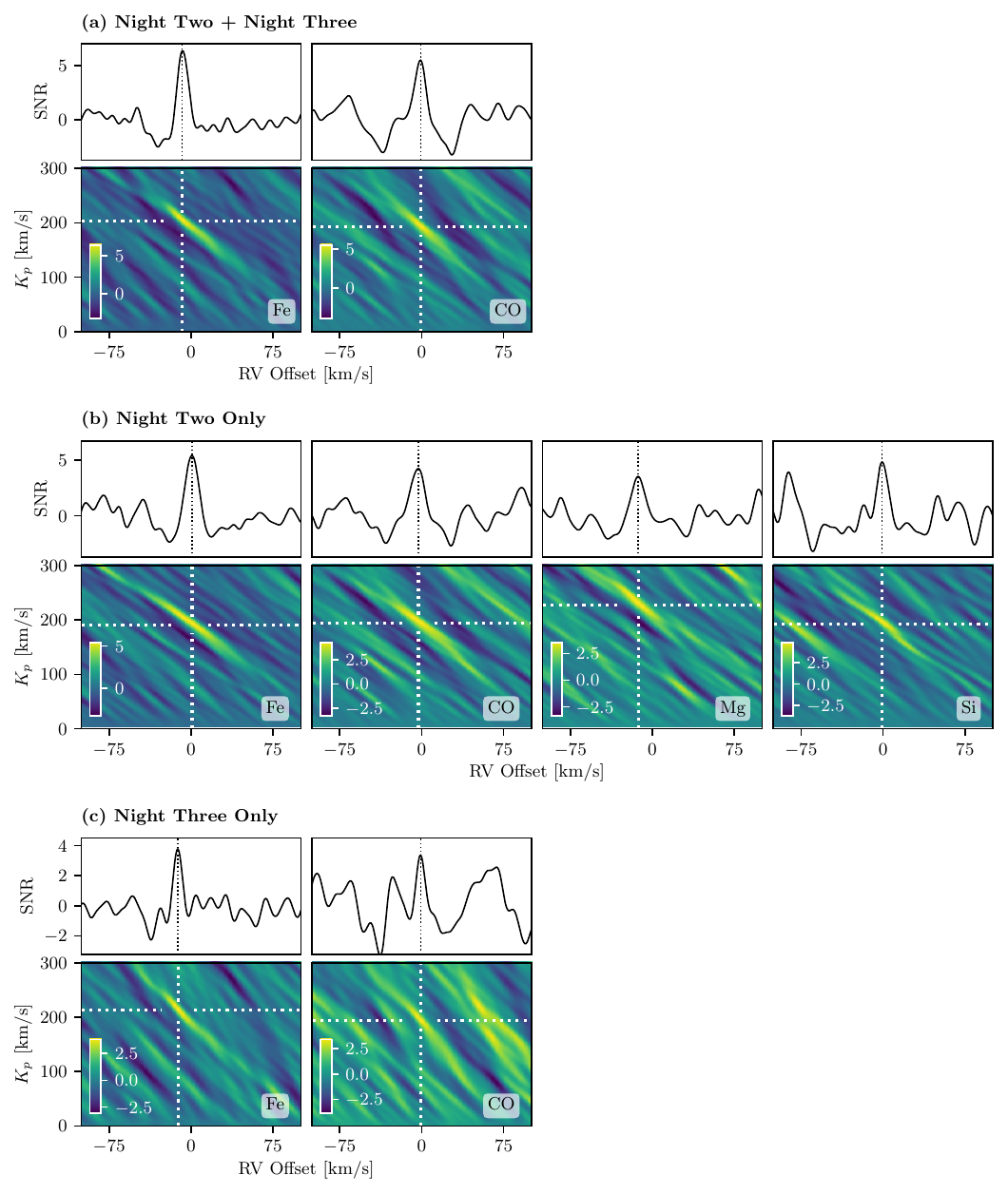}
    \caption{The results of cross-correlating our observations with model spectra informed by our atmospheric retrievals. The panels are as described in the caption of Figure \ref{fig:ccf-results}.}
    \label{fig:retrieval-ccf}
\end{figure*}

{Figure \ref{fig:retrieval-ccf} shows the results of cross-correlating our observations with model spectra generated using the T-p profile and atmospheric abundances from our retrieval analysis. These updated spectra yielded higher detection significances for Fe and CO, but slightly lower significances for Si and Mg. This may suggest that Fe and CO contribute more substantially to the information content of the atmospheric retrievals.}

\section{Non-Detections and Model Injection/Recovery Tests}
\label{app:non-detects}

\begin{figure*}
    \centering
    \includegraphics[]{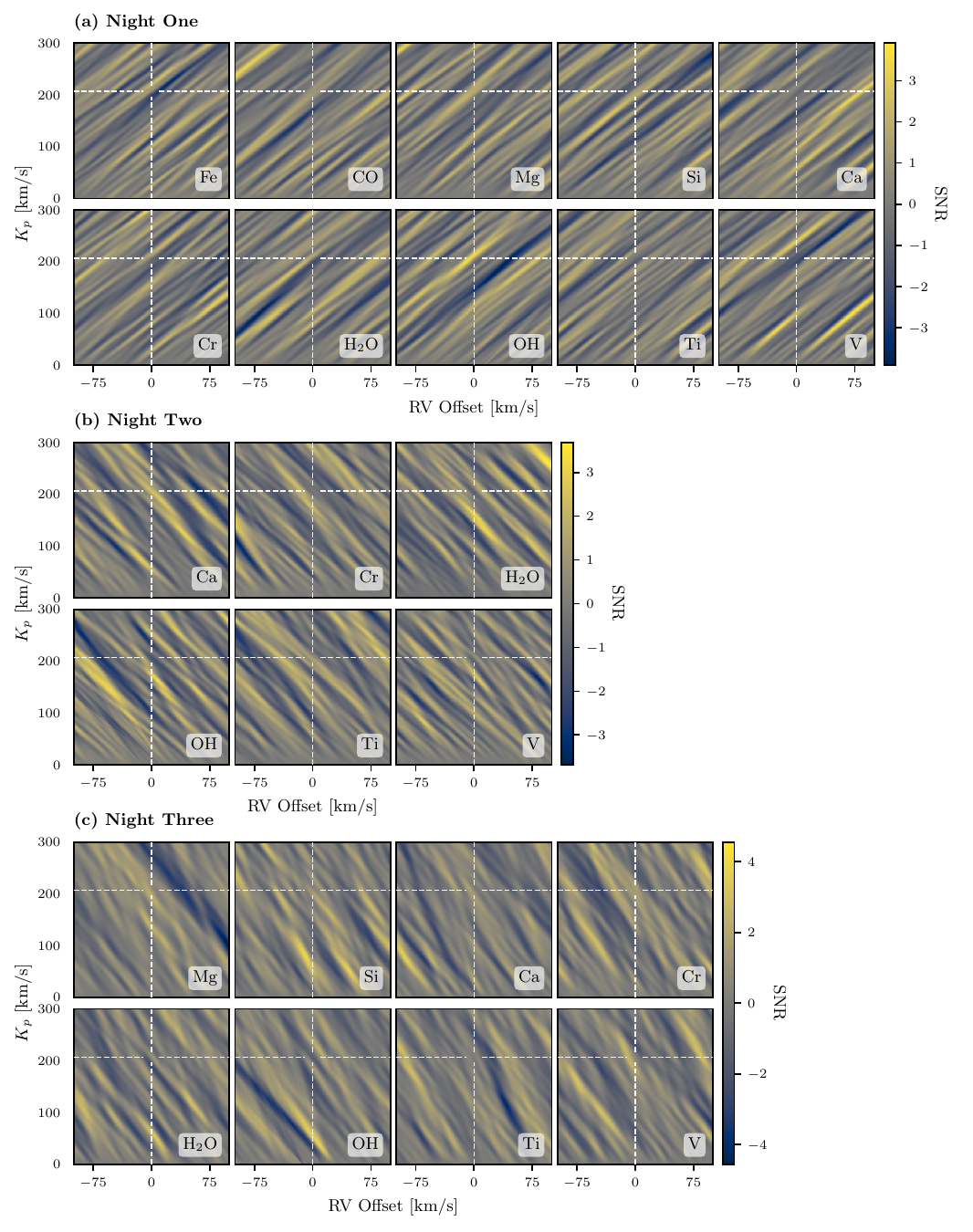}
    \caption{$K_p$-RV maps for the species not detected in our cross-correlation analysis.}
    \label{fig:non-detecs}
\end{figure*}

Figure \ref{fig:non-detecs} shows the $K_p$-RV maps for the species we did not detect in our cross-correlation analysis. There were no significant signals present on N1, likely due to the low data quality; while various species resulted in non-detections on N2 and N3. 

\begin{figure*}
    \centering
    \includegraphics[]{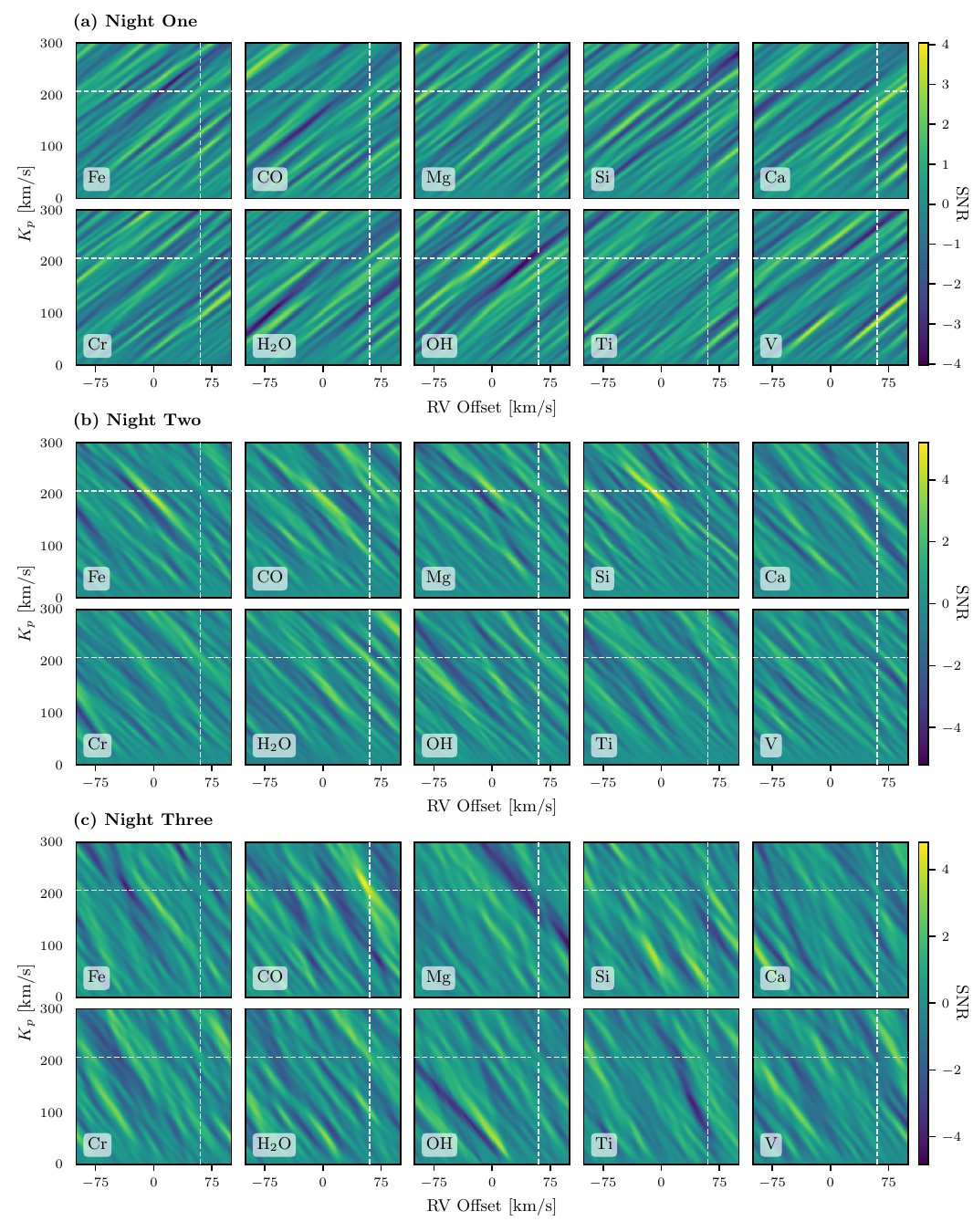}
    \caption{The results of the model injection/recovery tests. }
    \label{fig:injections}
\end{figure*}

We further investigated our non-detections through model injection/recovery tests, as discussed in Section \ref{sec:ccf-results}. The results are shown in Figure \ref{fig:injections}. Interestingly, none of the injected models were recovered at $>5\sigma$; only CO yielded a tentative recovery in N2 and N3 at the $\sim$3--4$\sigma$ level.

\section{Corner Plots}
\label{app:corner}

\begin{figure}
    \centering
    \includegraphics[width=\linewidth]{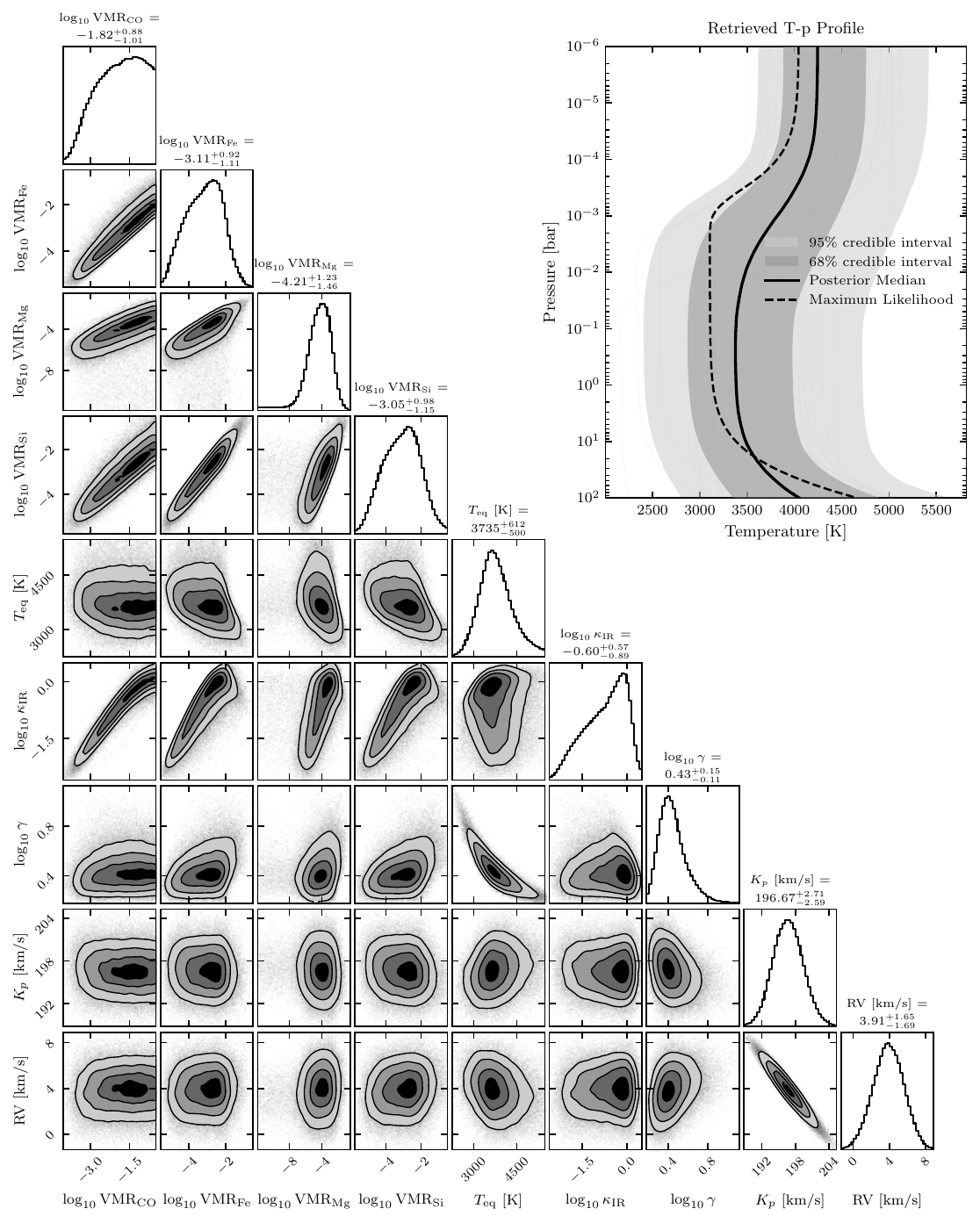}
    \caption{Corner plot and retrieved T-p profile for the free-chemistry retrieval.}
    \label{fig:freecorner}
\end{figure}

\begin{figure}
    \centering
    \includegraphics[width=\linewidth]{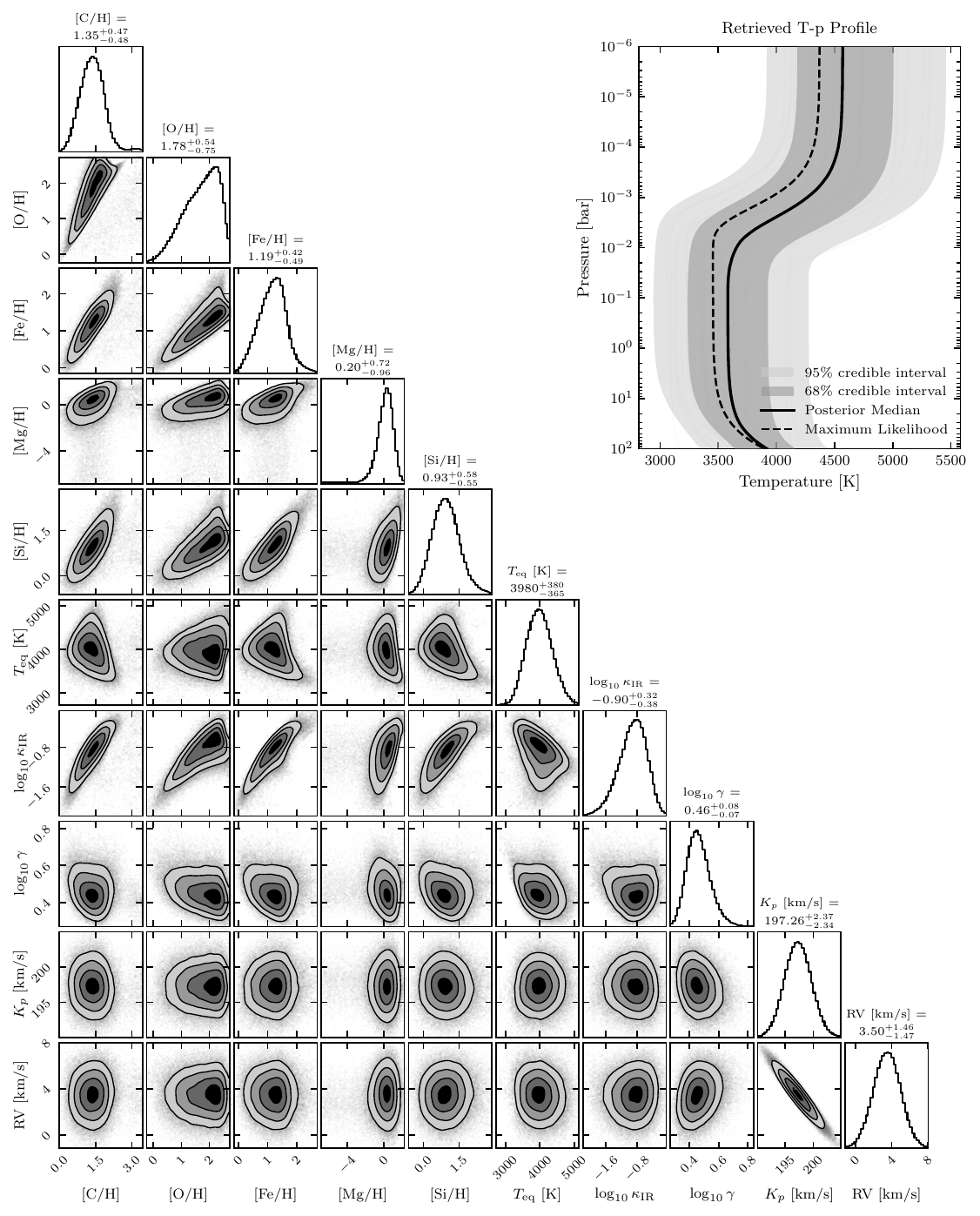}
    \caption{Corner plot and retrieved T-p profile for the chemical equilibrium retrieval.}
    \label{fig:chemeqcorner}
\end{figure}

Here we present the corner plots and retrieved T-p profiles for our free-chemistry retrieval (Figure \ref{fig:freecorner}) and our chemical equilibrium retrieval (Figure \ref{fig:chemeqcorner}). The posteriors are also listed in Table \ref{tab:retrievals}.

\bibliography{sample701}{}
\bibliographystyle{aasjournalv7}

\end{document}